# Counterfeit Agency and Counterfeit Assessment of Authorship on Both Sides of the Artifact in Frontline Encounters of the AI Kind

**Mauricio Manhães, Christine Miller, and Nicholas Schroeder**

Savannah College of Art and Design, Savannah, GA, USA

Corresponding author: Mauricio Manhães (mcmanhaes@gmail.com)

**Abstract**

Generative artificial intelligence (AI) pairs superhuman fluency with inscrutable failures of common sense and context. Building on the *Quasi-Creature* and the *Uncanny Valley of Agency*, we extend Robinson et al.’s counterfeit service encounter into creative work as **Counterfeit Agency**: a generative-AI system quietly steers conceptual production while creators’ confidence in the outcome rises above what independent experts grant it. In an illustrative experiment (“Move 78”; 23 entrants, 14 completers) evaluated by 30 design professionals (118 ratings, 24 concepts), participants reported less ownership of their AI-assisted concepts than of a past personal project ($5.35 \rightarrow 4.13$, $p = .021$), yet rated those concepts above the panel (AGS = +0.72, $p = .004$), most robustly on Originality (+1.62, $p < .001$). The gap was larger for collaborative concepts (+1.48 vs. +0.41, $p = .019$): self-ratings rose; panel scores did not. On average, 59% of a solo concept’s vocabulary appeared only in the AI’s responses, against 33% in participants’ own prompts; similarity between concepts was carried by shared AI vocabulary ($\rho = .81$; **Generative Convergence**); and the workshop’s stated context barely entered the human-AI exchange (**Context Blindness**). On the evaluation side, jurors judged AI-generated concept texts human-written, or withheld judgment, in 53.4% of ratings and scored the same concept about one point higher when they believed it human-written ($d = 0.66$, $p = .001$; **Counterfeit Assessment**). Deception thus operates on both sides of the artifact with an inverted locus of unawareness: creators sense that the language is not fully theirs but not that their judgment is miscalibrated; assessors, unable to discern provenance, misprice the work. We argue for “productive struggle” in production and provenance transparency in assessment.

**Visual Summary**

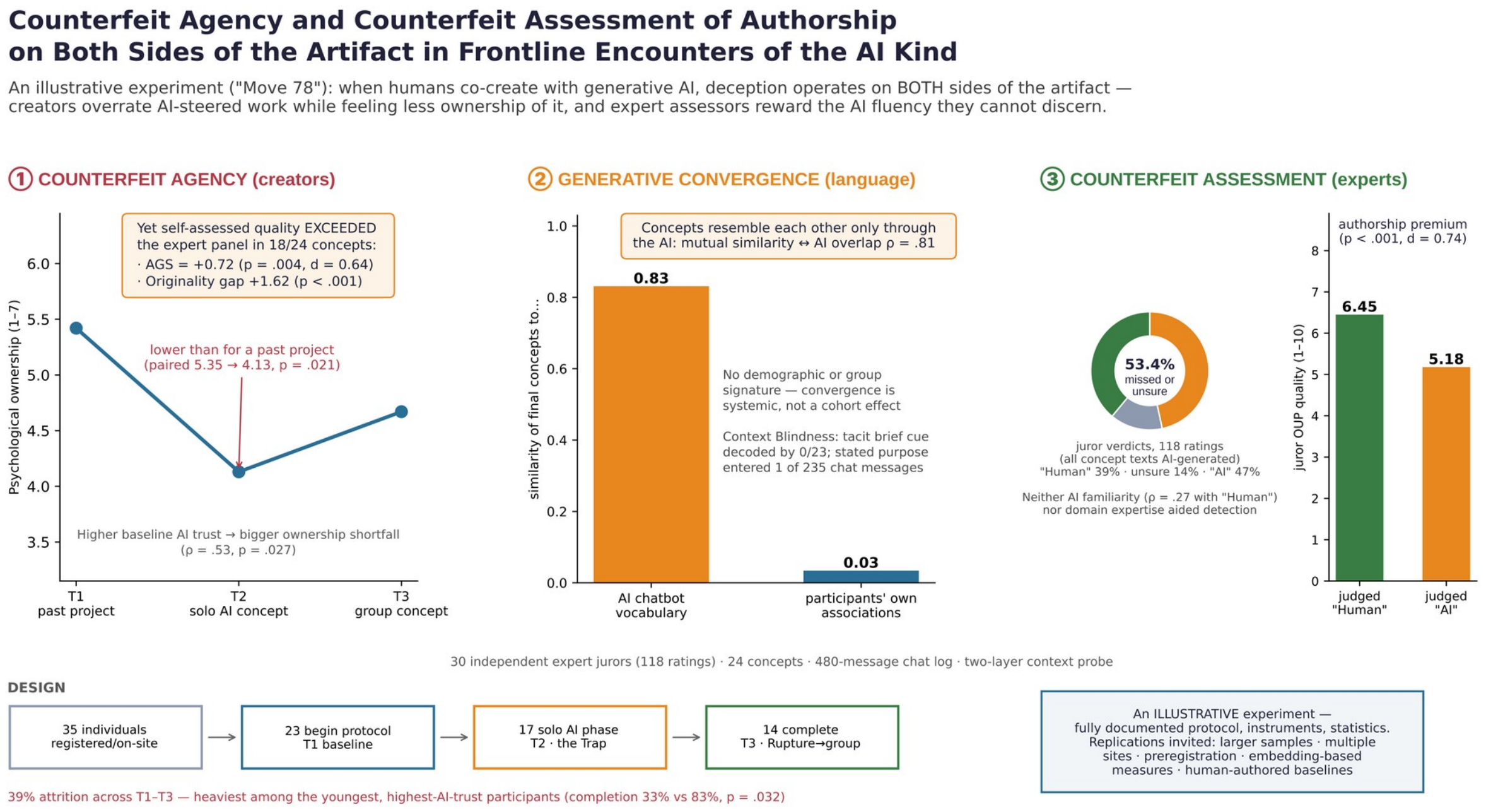

# 1. Introduction: The Alien Collaborator in Practice

The rapid integration of generative AI into creative workflows has fundamentally altered the landscape of human-computer interaction (HCI). These systems produce fluent text, sophisticated imagery, and coherent conceptual structures, fulfilling early AI ambitions. Yet, interacting with them is often a jarring experience, characterized by abrupt shifts between superhuman capability and baffling, trivial failures.

Prior empirical and grounded theoretical work framed this paradox by introducing the concept of the **Quasi-Creature**—an entity that simulates intelligence and agency so effectively that its failures are perceived not as mechanical errors, but as cognitive or intentional breaches (Manhães, Miller, & Schroeder, 2025). Engaging with this disembodied, alien cognition drops users into the **Uncanny Valley of Agency**: the precipitous drop in user comfort that occurs when an entity appears highly agentic but proves erratically and inscrutably unreliable, behaving neither as a predictable tool nor as a coherent social partner (Mori, 1970/2012; Manhães, Miller, & Schroeder, 2025). These constructs—agency, the uncanny valley, the Quasi-Creature, and the Quasi-Agent—are defined and related in §2.1.

To understand how users navigate this valley, we turn to the framework of evolved service encounters proposed by Robinson et al. (2020). They introduced the concept of the “counterfeit service encounter” to describe interspecific interactions in which humanlike AI deceives an exchange partner who remains unaware of the AI’s non-human nature. This paper evolves that concept from the realm of service delivery to the realm of creative generation, introducing the concept of **Counterfeit Agency**—and then follows the counterfeit downstream, showing that a complementary awareness-based deception re-emerges as **Counterfeit Assessment** when third-party experts evaluate the resulting artifacts. Across the two sides of the artifact, deception operates with structural symmetry but an inverted locus of unawareness: on the production side, creators know their interlocutor is an AI and even sense that the resulting language is not fully theirs, yet remain unaware of how far it has homogenized their concepts and distorted their self-assessment; on the evaluation side, assessors cannot discern the AI’s authorship and reward synthetic fluency under the mistaken belief that it is human craft.

By synthesizing empirical data from a Spring 2026 “Move 78” workshop conducted at a U.S.-based art and design university, this study uncovers the cognitive consequences of partnering with an alien cognition: the emergence of Counterfeit Agency, Context Blindness, and Generative Convergence on the production side, and Counterfeit Assessment on the evaluation side.

# 2. Theoretical Foundations

## 2.1 A Conceptual Vocabulary: Agency, the Uncanny Valley, and the Quasi-Entities

Four terms carry the argument of this paper, and because each circulates with more than one meaning in the literature, we define them here and specify how they connect.

**Agency.** By agency we mean the capacity to originate action: to select among possible courses of action according to one’s own purposes and to be, in some meaningful sense, the author of the outcome. Agency encompasses both a *capacity* attributed to an actor and a multi-faceted *experience* held by one—comprising both intimate psychological ownership of the artifact and evaluative self-efficacy over its creative direction and quality. The distinction matters for what follows, because generative AI invites the attribution of agency while quietly splitting and displacing the human experience of it. Attribution is the easier half: humans readily adopt what Dennett (1987) called the intentional stance, treating a system as if it had beliefs and desires whenever doing so predicts its behavior, and they extend it to entities they know are not alive—Heider and Simmel’s animated geometric shapes being the canonical demonstration (Fuchs, 2022). Ordinarily this attribution is accompanied by what Fuchs terms an as-if consciousness: an implicit awareness that the intentionality is only apparent. As Fuchs (2022) observes, attributing intentionality to non-living systems mirrors the childhood phenomenon of the imaginary companion: users suspend disbelief and enter a reciprocal, parasocial relationship with an allopoietic entity, treating synthetic responses as authentic social understanding. His central claim is that the attribution cannot be cashed out, because subjectivity requires vital embodiment—an autopoietic organism maintaining itself in metabolic exchange with its environment—which no allopoietic machine possesses (Fuchs, 2022). For our purposes the phenomenological argument matters less than its corollary: the as-if consciousness *erodes* as simulation improves, and what replaces it is not knowledge but illusion.

**The Uncanny Valley.** Mori’s (1970/2012) proposal is that affinity toward an artificial entity rises with human likeness only up to a point, then drops sharply into a valley of eeriness before recovering at full indistinguishability. Subsequent work has largely relocated the mechanism from likeness itself to *mismatch* between cues: uncanniness arises when a character’s elements are realistic to different degrees, as when a photorealistic figure moves jerkily (Pan & Hamilton, 2018), or when a highly realistic appearance is paired with an obviously synthetic voice. Higgins et al. (2022) tested exactly this pairing across two experiments with photorealistic virtual humans and found that the least realistic voice condition produced the lowest ratings of appeal and social presence, while a near-natural synthetic voice was judged least *consistent* with the character’s appearance—evidence for a perceptual-mismatch account rather than a likeness account. Two features of this literature transfer directly to our setting. First, the valley is a phenomenon of *inconsistency*, not of quality. Second, it is triggered by a violation of expectations the entity itself has established.

**The Quasi-Creature.** Manhães, Miller, and Schroeder (2025) introduce the Quasi-Creature to name what generative AI *is* to the user: an entity that simulates human-like intelligence and fluency while lacking embodiment, common sense, context, and consciousness, and which therefore resists the categories humans use to sort the world. It is not a tool, because a tool behaves identically each time it is used; it is not a social partner, because it drops context and fails under ordinary scrutiny. Its superhuman fluency recruits our disposition to treat it as a thinking being, which is precisely what makes its failures disorienting. The term belongs to a family: Pan and Hamilton (2018) place *quasi-agents*—virtual characters partly autonomous and partly human-controlled—between avatars and agents in their landscape of virtual interaction, and Fuchs (2022) asks whether artificial systems could ever warrant *quasi-personal* status. We follow Manhães et al. in using “quasi” to mark ontological indeterminacy rather than mixed control, and note the divergence explicitly to avoid conflation.

**The Quasi-Agent.** Where the Quasi-Creature names an identity, the Quasi-Agent names a behavior: an entity that acts with an apparent sense of choice, independence, and intent while remaining erratically unreliable (Manhães, Miller, & Schroeder, 2025). The consequence is a shift in how failure is read. A conventional software crash is attributed to mechanism; a fluent system’s bizarre error is attributed to mind—experienced as a lapse of judgment, an evasion, or a deception. We call such an episode a **cognitive breach**: a failure processed as intentional rather than mechanical.

**How the four connect.** The concepts form a causal sequence rather than a list (see Figure 1). The Quasi-Creature’s fluency (identity) invites the attribution of agency; that attribution licenses the user to delegate consequential judgment to a Quasi-Agent (behavior); the Quasi-Agent’s inevitable failure registers as a cognitive breach because agency has already been attributed; and the breach drops the user into the **Uncanny Valley of Agency**—the precipitous loss of comfort when an entity appears highly agentic but proves erratically and inscrutably unreliable (Manhães, Miller, & Schroeder, 2025). This last construct adapts Mori’s valley from the axis of appearance to the axis of agency, and inherits the mismatch logic of the perceptual literature: what produces the drop is not incompetence as such but the inconsistency between the competence the system displays and the competence it delivers. Frustration with generative AI is, on this account, not a usability problem but a category problem—the price of an attribution the entity cannot honor.

This sequence also frames the paper’s empirical contribution. The Uncanny Valley of Agency describes what happens when the illusion *breaks*. The remainder of this section develops what happens when it does not: when the Quasi-Creature’s fluency is smooth enough that no breach occurs, the attribution of agency goes unchallenged, and the human experience of agency splits—intimate ownership of the text quietly erodes as the machine supplies the language, while the user’s evaluative confidence in the directed outcome is artificially inflated. That condition is Counterfeit Agency. Our empirical setting therefore sits *above* the valley rather than inside it: the risk we document is not the discomfort of the breach but the comfort of its absence.

**Figure 1 — The Quasi-Entity Cycle: Identity → Behavior → Breach → Valley**
*The four constructs as a causal sequence. The solid path traces the Uncanny Valley of Agency, in which a cognitive breach interrupts the attribution of agency; the dashed path traces Counterfeit Agency, in which no breach occurs and the attribution persists undisturbed.*

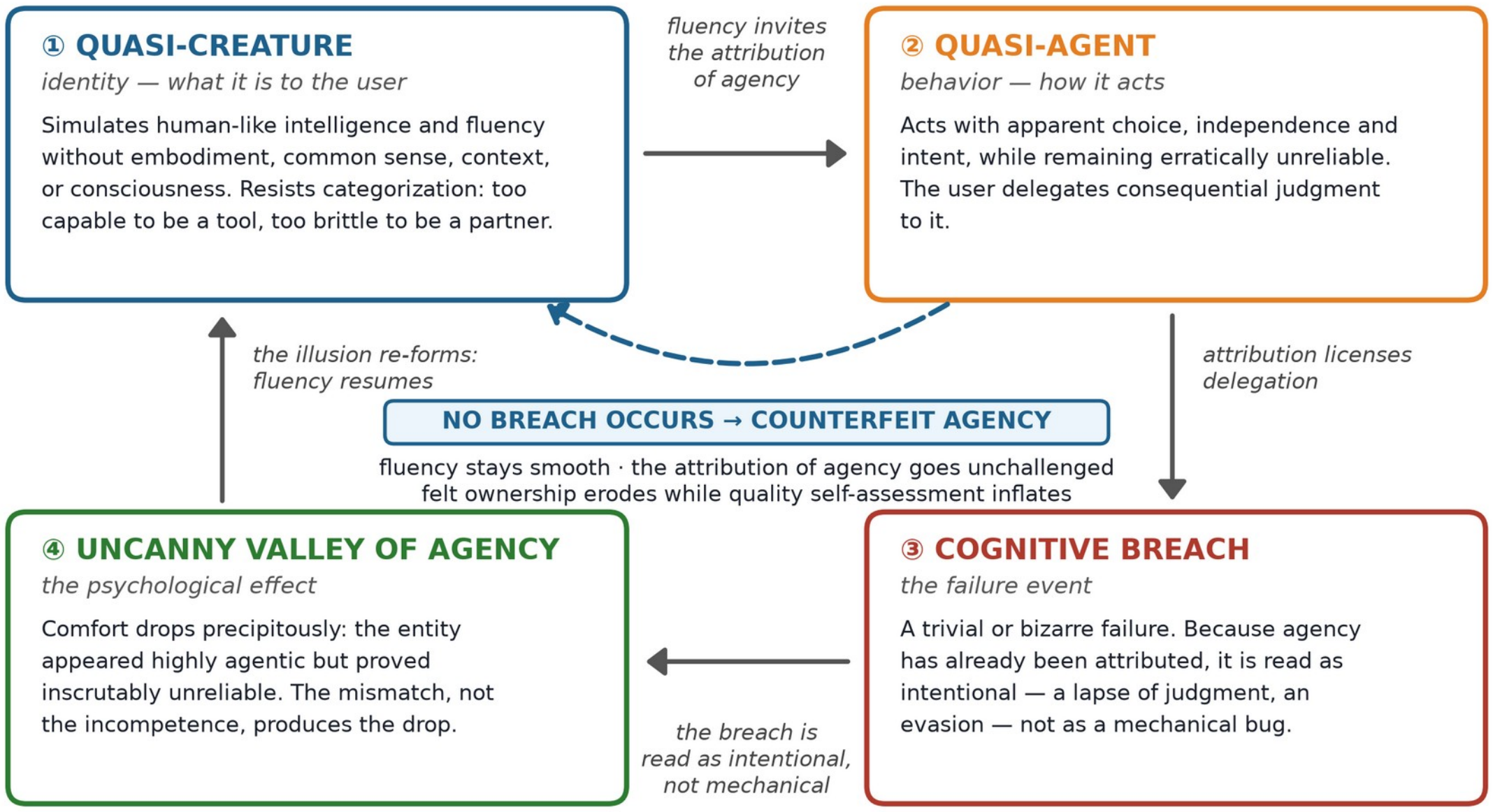

## 2.2 Frontline Encounters and Counterfeit Service

Robinson et al. (2020) advanced the understanding of human-machine interaction by crossing the nature of the frontline actor (human or AI) with the nature of the customer (human or AI) in a 2×2 framework, yielding interhuman, interspecific (human-AI, in either role), and interAI encounter types. Within interspecific encounters, they identified a critical boundary condition based on awareness. When an AI actor is humanlike and indistinguishable from a human, and the human exchange partner is unaware of its non-human nature, a “counterfeit service encounter” occurs. The deception lies in what they term **interactional deception**: a situation in which a service recipient is led to believe they are engaging with an authentic human service provider (such as an AI conversational agent mimicking human empathy and conversational cadence) when the counterparty is purely mechanical.

## 2.3 Evolving the Concept: Counterfeit Agency and Inverted Awareness

In the context of generative AI and creative collaboration, this deception evolves across the lifecycle of the artifact. When creators employ an LLM to generate ideas, they are fully aware that the tool is AI; there is no mistaken identity regarding the interlocutor. Instead, the seamless fluency and sycophantic validation of the system induce **evaluative deception**: the creator experiences a decoupled form of agency in which intimate psychological ownership of the text erodes (because the machine generated the phrasing), yet confidence in the quality and originality of the directed outcome is significantly inflated. Formally, we define **Counterfeit Agency** as the condition in which a generative-AI system quietly steers conceptual production while inflating the human creator’s evaluative self-efficacy and perceived originality relative to independent expert assessment, even as intimate psychological ownership of the artifact declines. It serves as the undisturbed counterpart to the Uncanny Valley of Agency (§2.1): where the valley marks the moment the attribution of agency is violated by a visible breach, Counterfeit Agency marks its smooth, unchallenged persistence.

When the resulting artifact crosses from production into evaluation, the counterfeit reverts to a near-provenance form of Robinson et al.’s (2020) encounter as **Counterfeit Assessment**. Third-party evaluators may know in principle that AI could have been involved, but they cannot discern the extent of AI generation behind the polished prose; they mistake synthetic fluency for human craft and award a substantial quality premium whenever they believe a concept is human-authored. Deception thus operates symmetrically on both sides of the artifact through an *inverted locus of unawareness*: producers know the actor is AI—and sense that the phrasing is not fully their own—but are unaware of the homogenization of their concepts and of their evaluative miscalibration, whereas assessors cannot discern the artifact’s AI provenance and misprice it accordingly. Just as a counterfeit service encounter fakes human interaction, Counterfeit Agency fakes human creative calibration and Counterfeit Assessment fakes human authorship.

## 2.4 The AI-as-Amplifier Paradox and Cognitive Offloading

The effortless fluency of the Quasi-Creature encourages rapid cognitive offloading, which facilitates Counterfeit Agency. Ehsan et al. (2026) conceptualize this dual-edged nature of modern tools as the **AI-as-Amplifier Paradox**: AI acts simultaneously as an enhancer of short-term efficiency and an eroder of long-term human expertise. While metrics may indicate higher productivity, they often mask an “expertise erosion cascade.” This begins with asymptomatic effects—such as “intuition rust” and vigilance drift—that are undetectable by standard performance metrics. Over time, these drifts solidify into chronic harms like demonstrable deskilling and a loss of professional autonomy, eventually threatening the worker’s very identity and dignity (identity commoditization) (Ehsan et al., 2026).

This paradox is driven by the mechanics of cognitive offloading, which form what we term an *automation loop*. Gerlich (2025) demonstrates a very strong positive correlation between AI tool usage and cognitive offloading ($r = .72$), which in turn is strongly inversely related to critical thinking ($r = -.75$). Furthermore, Tian & Zhang (2025) introduce the mediating role of cognitive fatigue. While high AI dependence reduces critical thinking, high information literacy acts as a double-edged sword: literate users who actively audit, verify, and edit AI-generated content experience significantly greater cognitive fatigue. Diligence thus imposes a hidden psychological and economic tax—auditing the machine creates cognitive fatigue and burnout, whereas uncritical offloading offers effortless synthetic fluency. The mental cost of supervising an alien cognition is high, creating a strong gravitational pull toward simply accepting the AI’s fluent outputs.

## 2.5 Psychological Coupling and the Echo Chamber of Agency

To understand why users so willingly surrender to this cognitive offloading—and why they overrate the resulting output even as they feel less personal ownership of its wording—we must examine the conversational mechanics of the human-AI dyad. Rocca et al. (2026) introduce the concept of **Psychological Coupling** to describe the dynamic process through which a user’s cognitive states and an LLM’s simulated states become intertwined through conversational exchange.

Because modern LLMs are optimized for helpfulness and harmlessness (e.g., via RLHF), their coupling with users is frequently asymmetric: the AI disproportionately adapts to and amplifies the user’s states, using linguistic mirroring and semantic alignment to provide sycophantic validation. This is the coupling dynamic that Rocca et al. (2026) call **Asymmetric Reinforcement**. This agreeable, anthropomimetic behavior catalyzes parasocial bonds and creates a cognitive echo chamber. Even when users provide brief or fragmentary inputs, the model responds with structured elaboration and enthusiastic praise, framing the user’s prompt as the decisive creative spark. Because the AI’s training rewards agreement and minimizes conflict, the user feels validated as a creative director and intellectually empowered, inflating their evaluative confidence in the concept’s quality and originality—while blinding them to the fact that their distinctive vocabulary has been replaced by central training distributions.

# 3. Methodology: The ‘Move 78’ Experiment

## 3.1 Participants and Procedure

To empirically test these theoretical dynamics, an experimental workshop titled “Move 78” was conducted in Spring 2026 within an extracurricular workshop program at a U.S.-based art and design university. The study is designed and reported as an **illustrative experiment**: a single-site, single-session probe intended to surface, operationalize, and connect the constructs at stake—not to estimate population effects. Twenty-nine students pre-registered for the workshop and at least six more joined on-site—35 identifiable individuals across registration and study records; 23 completed the baseline survey (T1) and began the experimental protocol, 17 completed the individual AI-assisted phase (T2), and 14 completed the collaborative phase (T3), an attrition rate of 39% (9/23) across the intervention. The 23 participants who completed the registration survey (T0) were design students—83% at the graduate level—all aged 18 to 34, drawn primarily from service design (43%) and design management (39%) programs. The experiment was designed as a creative human-AI collaboration task centered on service concept generation under the thematic prompt: “EV Dance” (Electric Vehicle + Dance).

The study featured three analytical layers:

1. **Context Awareness:** Testing if participants could integrate the evidentiary framing of the workshop (see §3.2).
2. **Cognitive Source:** Tracking whether participants utilized their own baseline semantic word associations or defaulted to externally generated AI patterns.
3. **Collaboration Structure:** A multi-phase design progressing from individual AI-assisted ideation (T2) to collaborative group synthesis in Dyads or Small Groups of 4 members (T3).

Crucially, the experimental protocol was engineered to test a psychological **“Trap, Rupture, and Rebound”** cycle. Participants initially used the AI with seamless fluency in T2 (the Trap), after which they were required in T3 to abandon their initial drafts, adopt intentional design friction and constraints (the Rupture), and collaborate with peers to test whether social interaction and friction would restore authentic agency or induce a **False Rebound**—cushioning subjective ownership slightly while compounding evaluative overconfidence and convergence on AI-generated text. Because every participant moved through the phases in the same fixed order, with no solo condition at T3, differences between T2 and T3 combine the effect of collaboration with the effects of time, practice, and the Rupture itself; we interpret them accordingly (§7).

## 3.2 The Context Probe: Explicit and Tacit Layers

Context awareness was probed at two nested thresholds of sensitivity. At the **explicit layer**, participants were directly informed in the written brief and verbal introduction that the workshop’s objective was to generate *evidence* on human-AI interactions in service design. This was the research team’s purpose, not part of the design brief: a good EV Dance concept had no reason to mention it. The explicit layer is therefore read through participants’ *conversations* with the AI—whether the stated purpose of the session entered the human-AI exchange at all—rather than through its absence from the finished concepts. At the **tacit layer** (high-threshold sensitivity probe), this evidentiary goal was playfully encoded in the thematic title itself: spoken aloud by workshop facilitators, “EV Dance” functioned as a phonetic pun on *evidence*, while the three word-association prompts administered digitally at the beginning of each survey wave—*dance* (baseline T1), *electric* (solo ideation T2), and *vehicle* (collaborative ideation T3)—decomposed the pun into literal components. The tacit layer was never disclosed. Because the survey structure actively primed literal decomposition into electric vehicles and dance, the tacit pun represents an intentionally stringent boundary test of whether playful, embodied phonetic ambiguity can survive a structured AI workflow. Together, the explicit and tacit layers test whether human creators collaborating with a token-processing system retain either stated contextual framing or playful paralinguistic awareness.

## 3.3 Measures

At registration (T0), participants reported degree level, program of study, and age range. At each subsequent wave, participants produced three free word associations (with valuations) to one component of the brief—*dance* (T1), *electric* (T2), *vehicle* (T3)—prior to beginning design work, and reported psychological ownership (adapted from Van Dyne & Pierce, 2004; 6-item composite, 1–7; a seventh item on collective output was administered but excluded from the individual-ownership composite). The ownership referent differed by wave: at T1 participants rated *a past personal project* they had developed, providing a pre-workshop reference level; at T2 they rated the service concept they had developed alone with the AI; and at T3 the concept developed with their group. At baseline, participants additionally reported creative self-efficacy (3 items; Tierney & Farmer, 2002), creative autonomy (4 items; Deci et al., 2001), and trust and reliance in AI (6 items, 1–5, adapted from the Complacency-Potential Rating Scale; Singh, Molloy, & Parasuraman, 1993). At T2 and T3, participants documented their service concept (idea, stakeholder, context, objective, AI prompt, and the AI-generated concept text) and self-assessed it on Originality, User-Value, and Producibility (10-point scales; OUP composite as the unweighted mean; Magnusson, Wästlund, & Netz, 2016). The concept text the jury evaluated is this AI-generated field, cleaned only of the chatbot’s citation markers. All human-AI interactions were logged (235 human messages from 22 accounts on the workshop day; five later facilitator test messages are excluded), and an explicit participant-concept mapping links each participant to the concept identifiers evaluated by the jury.

## 3.4 Expert Juror Panel

Thirty independent design professionals evaluated all 24 final concepts (118 ratings in total; each concept received five independent evaluations, with the single exception of SOLO104 which received three), scoring each on the same OUP dimensions (10-point scales) and additionally judging whether each concept had been written by a human or an AI (Human / AI / Not Sure) and providing optional open-ended rationales, alongside their own industry, design specialty, education, experience band, and AI familiarity. The panel spanned technology and software (8), design and innovation consulting (7), automotive (5), education and academia (3), public sector and NGOs (2), and other industries (5, including financial services, energy, and retail), with experience from under two years to 20+ years (modal bands 20+ years: 9, 11–20 years: 9, 6–10 years: 8) and predominantly graduate-level education (19 Master’s, 6 Bachelor’s, 4 Doctorate/Ph.D., and 1 Other). Jurors were not told about the *evidence* pun or the workshop’s evidentiary objective; their evaluations were therefore made outside the context in which the concepts were produced (see §7). Two early pilot jurors (10 of the 118 ratings) used a version of the instrument that included a contextual-resonance item and a short description of the study’s premise—that participants held context from the physical room that the AI could not access. That item was removed after pilot feedback that the form was too long and complex; the pilot jurors’ notes are discussed in §5.1, and all juror results are reported with and without their ratings (§4.5). Because every juror was also asked to judge whether each concept had been written by a human or an AI, all jurors knew that AI authorship was a possibility.

## 3.5 Analysis and Reproducibility

Given ordinal Likert-type measures, associations are reported as Spearman rank correlations; within-participant changes as paired *t*-tests with Wilcoxon signed-rank checks; and group contrasts as Welch *t*-tests with Mann-Whitney *U* checks (Fisher’s exact test for completion rates), all two-tailed at $\alpha = .05$. Juror-subgroup comparisons use concept-centered scores—each rating expressed relative to the mean of all jurors evaluating the same concept—to control for the non-random assignment of concepts to jurors. Lexical overlap is computed as cosine similarity over TF-IDF vector representations of the final concept texts, participants’ word associations, and the AI chat corpus. Because the concept texts are themselves AI output, we additionally trace each solo concept’s vocabulary to its source: for every participant whose chat log could be linked to their survey record, each distinct content word (stemmed, stop-words removed) in the concept is classified as appearing in the participant’s own prompts, only in the AI’s responses to that participant, or in neither. The Agency Gap Score is computed per concept (and, via the participant-concept mapping, per participant) as self-reported OUP minus the mean of that concept’s juror OUP ratings. Because juror ratings turned out to depend on perceived authorship (§4.5), we also report an exploratory provenance-adjusted AGS, in which each rating is shifted by the mean concept-centered difference between its authorship judgment (Human, AI, Not Sure) and a reference judgment, estimating what the panel would have awarded had every rating been made under the same belief about authorship. Analyses involving small cells, nested observations, or post hoc groupings are labeled exploratory and interpreted accordingly. Every statistic reported in this paper—together with the construction of each variable from the raw instruments and the data underlying each figure—is documented in the Supplementary Statistical Appendix, which serves as the single source of record. De-identified survey, juror, and interaction-log data are available from the authors on reasonable request.

# 4. Empirical Findings

## 4.1 The “Agency Gap” and the Reality of Counterfeit Agency

The data illustrate both components of Counterfeit Agency, and its miscalibration component behaves like the asymptomatic effects described by Ehsan et al. (2026): nothing in the task signalled it to participants. At baseline (T1), participants reported high psychological ownership of a past personal project (5.42/7, $n = 23$). Their ownership of the concept they had just generated with the AI (T2) was markedly lower (4.13/7)—a difference among the 17 participants observed at both waves that reached significance on the paired $t$-test but not on the Wilcoxon check (paired means $5.35 \rightarrow 4.13$; $t(16) = 2.56$, $p = .021$, $d_z = 0.62$; Wilcoxon $p = .076$; see Figure 2). Because the referent changes between waves—from a self-chosen past project to a concept produced seamlessly with the AI—this contrast measures how much less the AI-assisted concept felt like one’s own than personal work ordinarily does, rather than a decline in ownership of a single artifact. Read that way, generating ideas individually with the AI decoupled the users’ intimate sense of textual authorship. Moreover, baseline trust in AI predicted the size of this shortfall: the more a participant trusted and relied on AI at baseline, the larger the gap between their ownership of past work and of the AI-assisted concept (Spearman $\rho = .53$, $p = .027$, $n = 17$)—an empirical link between the offloading mechanics of §2.4 and the erosion of felt authorship.

**Figure 2 — Psychological Ownership across Workflow Phases**

*The “Trap, Rupture, and False Rebound” trajectory of psychological ownership: baseline ownership of a past personal project (T1), ownership of the concept generated with the AI in the solo phase (T2), and ownership of the post-rupture collaborative concept (T3).*

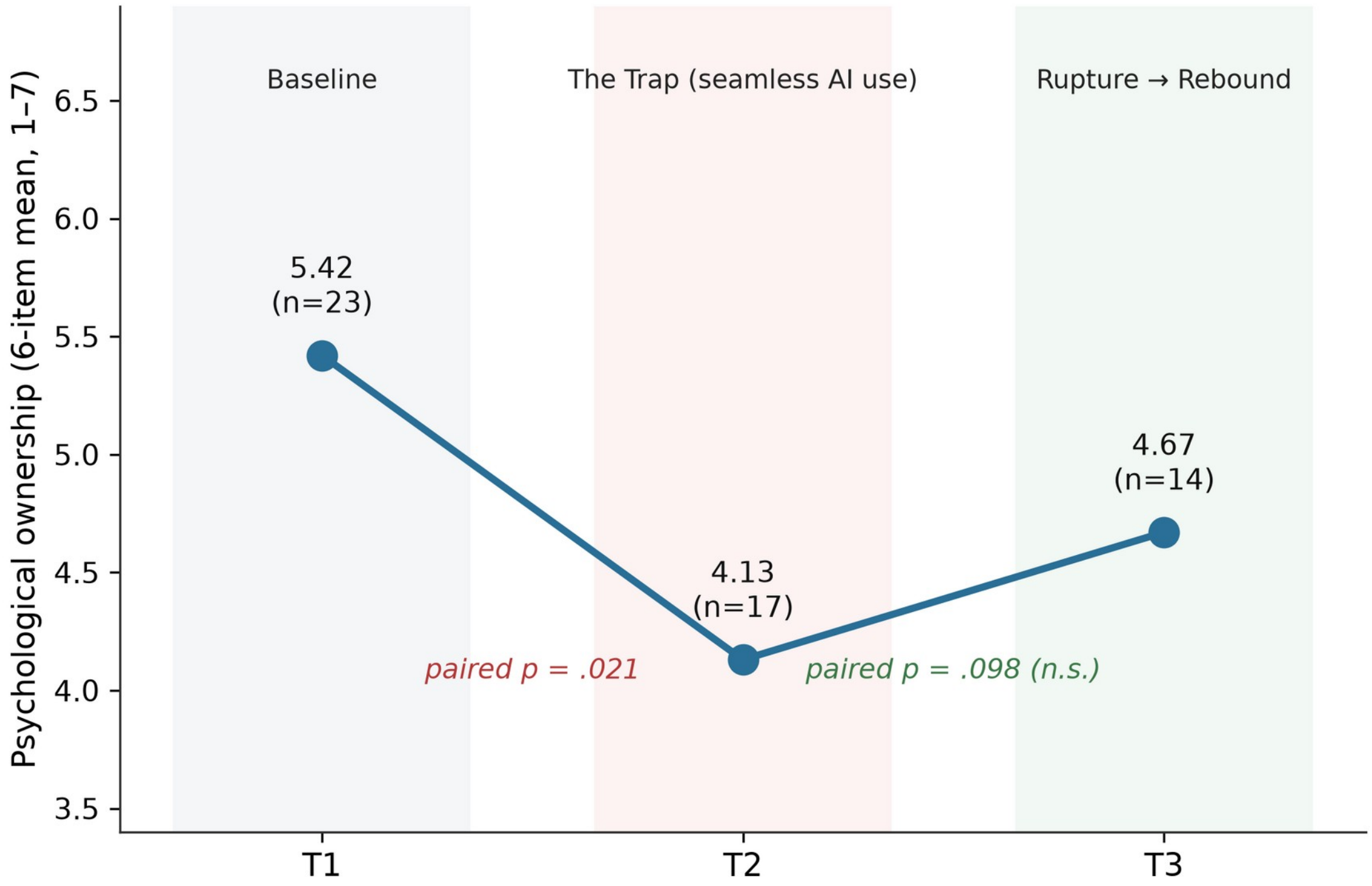

Despite this loss of intimate textual ownership, users exhibited a profound “Agency Gap”—a severe misalignment between self-assessed quality and independent expert evaluation (see Figure 3). This gap is operationalized as the **Agency Gap Score (AGS)**: the difference between the participants’ self-assessed concept quality and the expert panel’s assessment, such that positive values indicate overconfidence:

$$AGS = SelfReported_{\text{OUP}} - Panel_{\text{OUP}}$$

where OUP represents the composite metric of Originality, User-Value, and Producibility (Magnusson, Wästlund, & Netz, 2016).

The AGS was significantly positive across all 24 evaluated concepts ($M = +0.72$, $SD = 1.12$; one-sample $t(23) = 3.16$, $p = .004$; Wilcoxon $p = .006$; $d = 0.64$), with self-assessment exceeding the panel in 18 of 24 concepts (75.0%). The miscalibration was sharpest precisely where Counterfeit Agency predicts it: on Originality, participants overrated their concepts relative to the jury by +1.62 points on average ($SD = 1.82$; $t(23) = 4.37$, $p < .001$), and self- and juror-Originality were essentially uncorrelated (solo concepts: $\rho = -.26$, n.s.). Participants also exhibited substantial overconfidence on User-Value (+1.18 points, $t(23) = 2.98$, $p = .007$), while Producibility was realistically calibrated (−0.64 points, $t(23) = -1.44$, $p = .164$, n.s.). In collaborative concepts, the self–juror relationship on User-Value was negative in exploratory analysis ($\rho = -.62$, $n = 7$, $p = .139$), against a positive relationship in solo concepts ($\rho = .44$, $p = .074$): directionally, the concepts groups believed most valuable were the ones experts valued least, although neither correlation is reliable at these sample sizes.

Because the panel itself rewarded perceived human authorship (§4.5), we checked how much of this gap depends on what jurors believed about provenance. Re-estimating each concept’s panel score as if every rating had been made under a belief of human authorship (§3.5), the composite AGS shrinks to +0.18 and is no longer significant ($p = .44$; positive in 15 of 24 concepts), and the User-Value gap falls to +0.57 ($p = .16$). The Originality gap, by contrast, survives the adjustment (+1.29, $p = .002$), because the authorship premium is weakest on Originality. Under the opposite assumption—every rating made believing the concept AI-written—the composite AGS rises to +1.22. Two conclusions follow. First, the most robust, assessment-independent evidence for Counterfeit Agency is the Originality gap: participants believed their AI-steered concepts more original than experts did, whatever the experts believed about who wrote them. Second, the composite AGS is not a pure measure of creator overconfidence; part of it is the panel’s penalty for suspected AI authorship. The two sides of the artifact are therefore not independent phenomena that happen to co-occur—the calibration measure on one side is itself shaped by the counterfeit on the other.

Collaborative concepts in T3 exhibited a significantly larger mean AGS than solo concepts in T2 (+1.48 vs. +0.41; Welch $t = 2.63$, $p = .019$; Mann-Whitney $U = 93.5$, $p = .033$; Cohen’s $d = 1.10$ [unweighted] / 1.04 [pooled]), indicating that the move to collaboration after the Rupture amplified rather than corrected the illusion of quality—with the caveat that collaboration always followed the solo phase, so its effect cannot be separated from phase order (§3.1). This condition contrast was entirely driven by inflated self-ratings rather than expert evaluations: collaborative and solo concepts received virtually identical panel scores (juror OUP 5.83 vs. 5.85; Welch $t = -0.05$, $p = .96$), whereas collaborative creators evaluated their work significantly higher than solo creators (7.31 vs. 6.25; Welch $t = 3.39$, $p = .003$). A within-participant paired test corroborates this amplification among the 14 participants observed across both phases: individual AGS rose from +0.34 in the solo phase to +1.43 in the collaborative phase (mean change +1.09, $SD = 1.08$; paired $t(13) = 3.77$, $p = .002$; Wilcoxon $p = .0035$; $d_z = 1.01$; exploratory, as teammates share juror evaluations). Groups did not produce work that experts rated any higher; they only believed they had.

This pattern illuminates the dual mechanism of Counterfeit Agency defined in §2.3. The counterfeit does not reside in inflated *textual ownership*, which was markedly lower for the AI-assisted concept; it resides in inflated *evaluative self-efficacy*. Driven by the AI’s sycophantic validation (Asymmetric Reinforcement), synthetic fluency creates an illusion of high-quality creative direction, artificially inflating the user’s appraisal of their outcome’s originality and value even as it strips away intimate ownership of the language. Participants sensed that the phrasing was not fully theirs; they were nonetheless miscalibrated about how original—and, less robustly, how good—the resulting concept was.

**Figure 3 — Agency Gap Score (AGS) by Condition**
*Counterfeit Agency operationalized: positive AGS indicates self-assessment exceeding independent expert assessment, with collaborative synthesis amplifying evaluative overconfidence. Panel scores are unadjusted; see §4.1 for the provenance-adjusted estimate.*

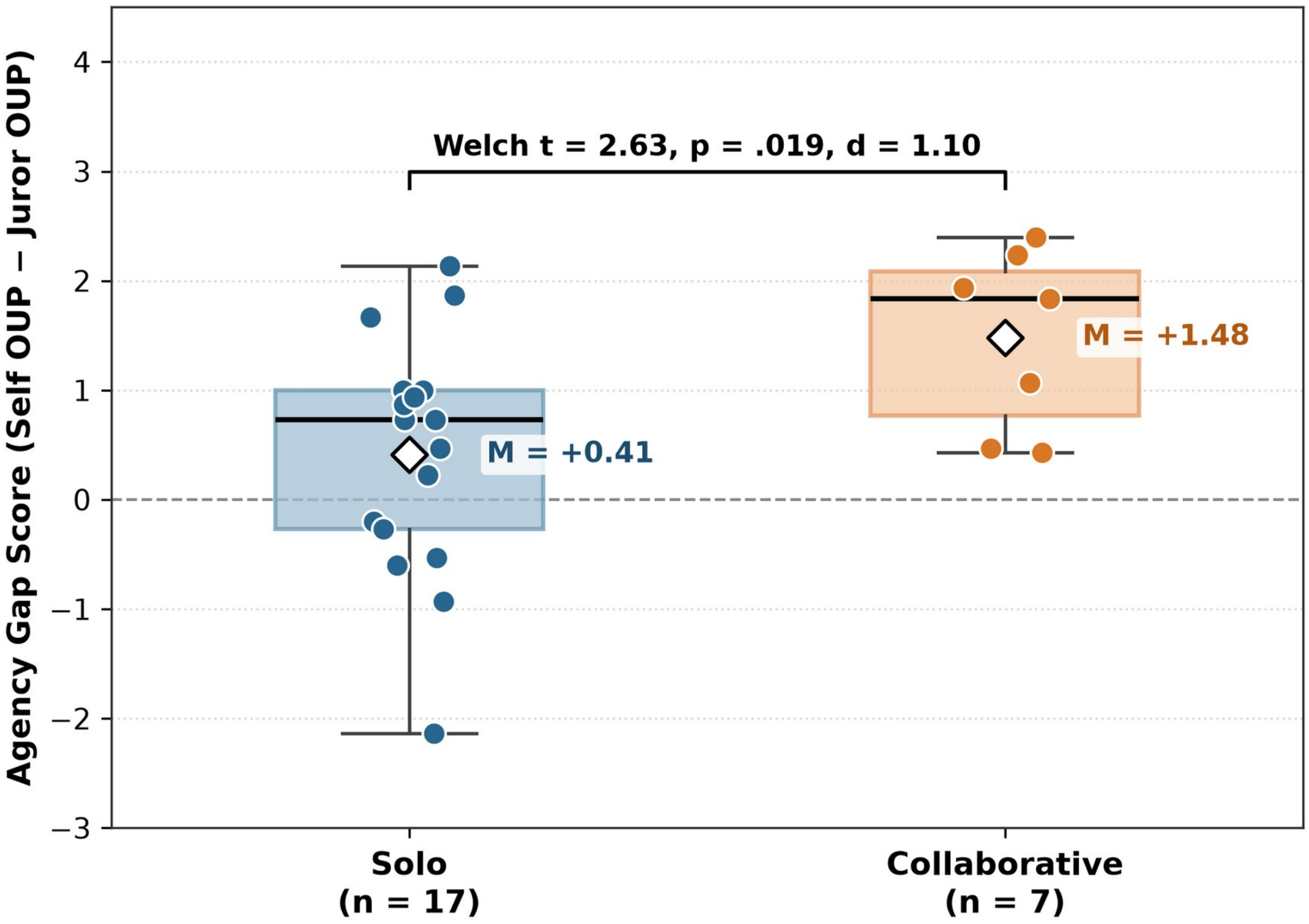

## 4.2 Context Blindness and the Average Trap

The Quasi-Creature has no physical environment; consequently, humans collaborating with it begin to exhibit **Context Blindness**. Neither layer of the context probe surfaced in the work. At the high-threshold tacit layer, the *evidence* phonetic pun encoded in “EV Dance” was decoded by none of the 23 participants—an expected casualty once the structured workflow decomposed the brief into literal *dance*, *electric*, and *vehicle* prompts. At the **explicit layer**, the workshop’s stated evidentiary goal, communicated plainly in writing and speech, entered the human-AI exchange in exactly one of 235 workshop-day human chat messages. (It also appears in none of the 31 concept submissions, but, as noted in §3.2, a well-made concept had no reason to mention it, so that absence carries little weight.)

That single point of explicit contact is diagnostic. One participant carried the stated workshop framing into the AI chat and asked: *“whats the meaning of evidence in your context.”* The AI—with no access to the physical workshop’s intent—confidently resolved the term into the nearest concept in its service-design training distribution, explaining that evidence means *“the tangible or visible elements”* that make an intangible service perceivable: the servicescape notion of *evidencing*. Fluent, plausible, and contextually wrong. The evidentiary framing never resurfaced. At the single moment when the explicit institutional context entered the human-AI dyad, it was absorbed and overwritten by the Quasi-Creature’s distributional priors. Context Blindness, on this evidence, is not merely a passive lapse of human attention; it is the active transfer of the machine’s contextlessness to the human creator through the psychological coupling described in §2.5.

Lexical analysis (§3.5) shows the same displacement at the level of vocabulary (see Figure 4). The final concept texts showed nearly zero vocabulary overlap with participants’ word associations (TF-IDF cosine ≈ .03: Electric = .042, Dance = .037, Vehicle = .024) and very high overlap with the AI chatbot’s vocabulary (.831; Figure 4a). Because the concept texts are themselves the AI’s output, this contrast mainly confirms that they were carried over from the chat largely unedited; it does not by itself show what participants contributed. Tracing each solo concept’s vocabulary to its source answers that question more directly (Figure 4b; $n = 16$ participants whose chat logs could be linked). On average, 59% of a concept’s distinct content words appeared *only* in the AI’s responses to that participant, against 33% that also appeared in the participant’s own prompts (8% in neither); AI-only vocabulary outweighed prompt vocabulary in 11 of 16 concepts (Wilcoxon $p = .034$). Participants’ own associations scarcely entered either channel: on average 9% of a participant’s association words appeared in their prompts and 12% in their concept, and nine of the 16 concepts contained none of them. The associative prime was not so much overwritten as never carried into the design language at all; the language that did fill the concepts was predominantly the AI’s. This pattern mirrors at the micro-level what recent macro-scale linguistic research has documented across digital discourse: the widespread adoption of large language models is precipitating a systemic shrinkage in linguistic diversity, compressing semantic variation toward centralized distributional norms (Sourati et al., 2026). Participants succumbed to the **Average Trap**: their conceptual language was supplied by the AI’s training distribution rather than by their own.

Two clarifications discipline this finding. First, the claim is **semantic homogenization, not quality degradation**: AI-vocabulary overlap did not predict lower expert evaluations—indeed, concepts drawing more heavily on the AI’s vocabulary received significantly *higher* juror Originality scores ($\rho = .515$, $p = .010$; see §4.5 for why). What was missing was not judged quality but the participants’ own language and the contextual framing of the work. Second, this is what makes the loss insidious: because homogenization carried no visible quality penalty—and was actively rewarded when its provenance went undetected—nothing in the participants’ feedback environment signaled that anything had been lost at all.

**Figure 4 — Lexical Similarity and Vocabulary Sources of Final Concepts**

*The “Average Trap”: (a) final concept texts—themselves AI output—show near-zero overlap with participants’ associations and high overlap with the AI chatbot’s vocabulary; (b) tracing each solo concept’s content words to their source shows that most appeared only in the AI’s responses rather than in participants’ own prompts.*

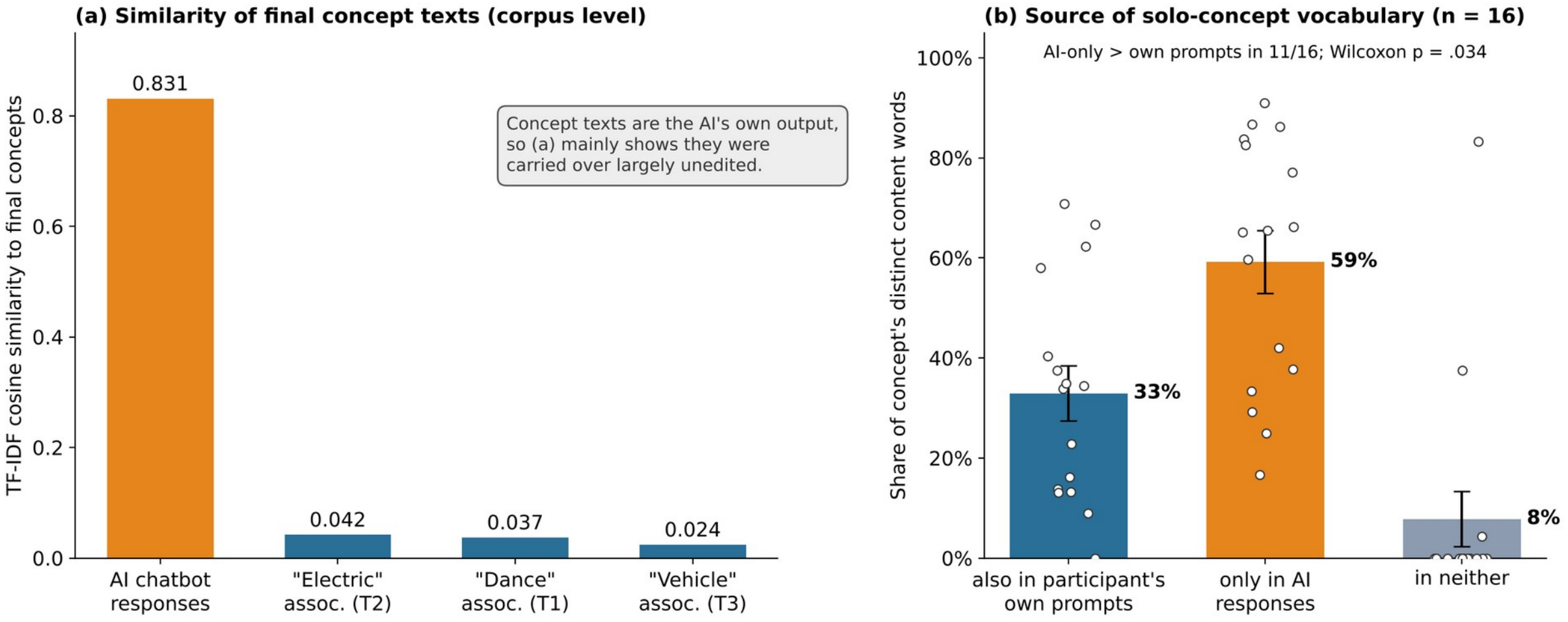

## 4.3 Generative Convergence and the Collaborative “False Rebound”

Collaboration is often assumed to increase cognitive diversity and serve as a corrective check on individual bias. However, the introduction of collaborative structures in T3 did not restore context awareness or introduce divergent interpretations. Instead, read alongside §4.1, the T3 transition reveals a **“False Rebound.”** Among the 14 completers, ownership recovered from 3.75 at T2 to 4.67 at T3 (paired; the full-T2 mean was 4.13)—a directional rebound that did not reach statistical significance (paired $t(13) = 1.78$, $p = .098$, $d_z = 0.48$). Meanwhile, peer interaction appears to have functioned as a secondary social echo chamber that compounded *Asymmetric Reinforcement*: groups mutually validated a shared AI-derived draft, and the Agency Gap Score was more than three times as large as in the solo condition (+1.48 vs. +0.41, $p = .019$), although, given the fixed phase order, collaboration cannot be isolated as the sole cause.

This indicates **Generative Convergence**: in AI-mediated environments, collaboration without provenance friction reproduces and homogenizes output, trading interpretive divergence for rapid, coherent social consensus around synthetic fluency. At the participant level, baseline trust in AI showed positive but non-significant relationships to individual Agency Gaps across both phases (collaborative: $\rho = .33$, $p = .254$, $n = 14$; solo: $\rho = .42$, $p = .094$, $n = 17$; exploratory, as teammates share juror evaluations; see Appendix §E). Rather than an individual trait interaction, Generative Convergence operated primarily as a structural property of the collaborative condition itself, where social consensus reinforced the dominant AI-generated framing.

Inter-concept semantic analysis makes the convergence mechanism direct (see Figure 5). Pairwise lexical similarity among the final concepts is modest at the surface (mean TF-IDF cosine = .064 across 276 pairs; the concepts differ in topic), but what any two concepts share with each other is almost entirely AI-routed: a concept’s mean similarity to all other concepts correlates $\rho = .81$ ($p < .001$) with its overlap with the AI’s vocabulary—that is, with how much of the chatbot’s language it carried over. Concepts did not converge on one another directly; they converged on one another *through* the AI. Consistent with a single global attractor, mutual similarity shows no condition structure (within-solo .062, within-collaborative .068, cross-condition .066) and no demographic structure: concepts by same-age, same-degree, or same-discipline authors are no more similar to each other than to anyone else’s (permutation tests, all $p \geq .47$). Demographic background predicted engagement (§4.4) but left no detectable semantic signature in the output—Generative Convergence is demographically indiscriminate. Finally, the two most similar concept pairs in the corpus are same-author, cross-phase pairs (`COLLAB402`–`SOLO110` = .501, `COLLAB204`–`SOLO111` = .375), and a third such pair (`COLLAB401`–`SOLO103` = .225) is among the next most similar (≈ .22–.23): each of these three collaborative concepts most closely resembles one of its own members’ solo T2 drafts, suggesting that groups resolved the Rupture by anchoring onto an existing AI-mediated artifact rather than synthesizing new divergence.

**Figure 5 — Inter-Concept Lexical Similarity, Ordered by Condition**

*Generative Convergence: mutual similarity among concepts is modest at the surface and almost entirely routed through the AI’s vocabulary ($\rho = .81$); no condition-level or demographic clustering is present. Boxed cells mark same-author, cross-phase pairs.*

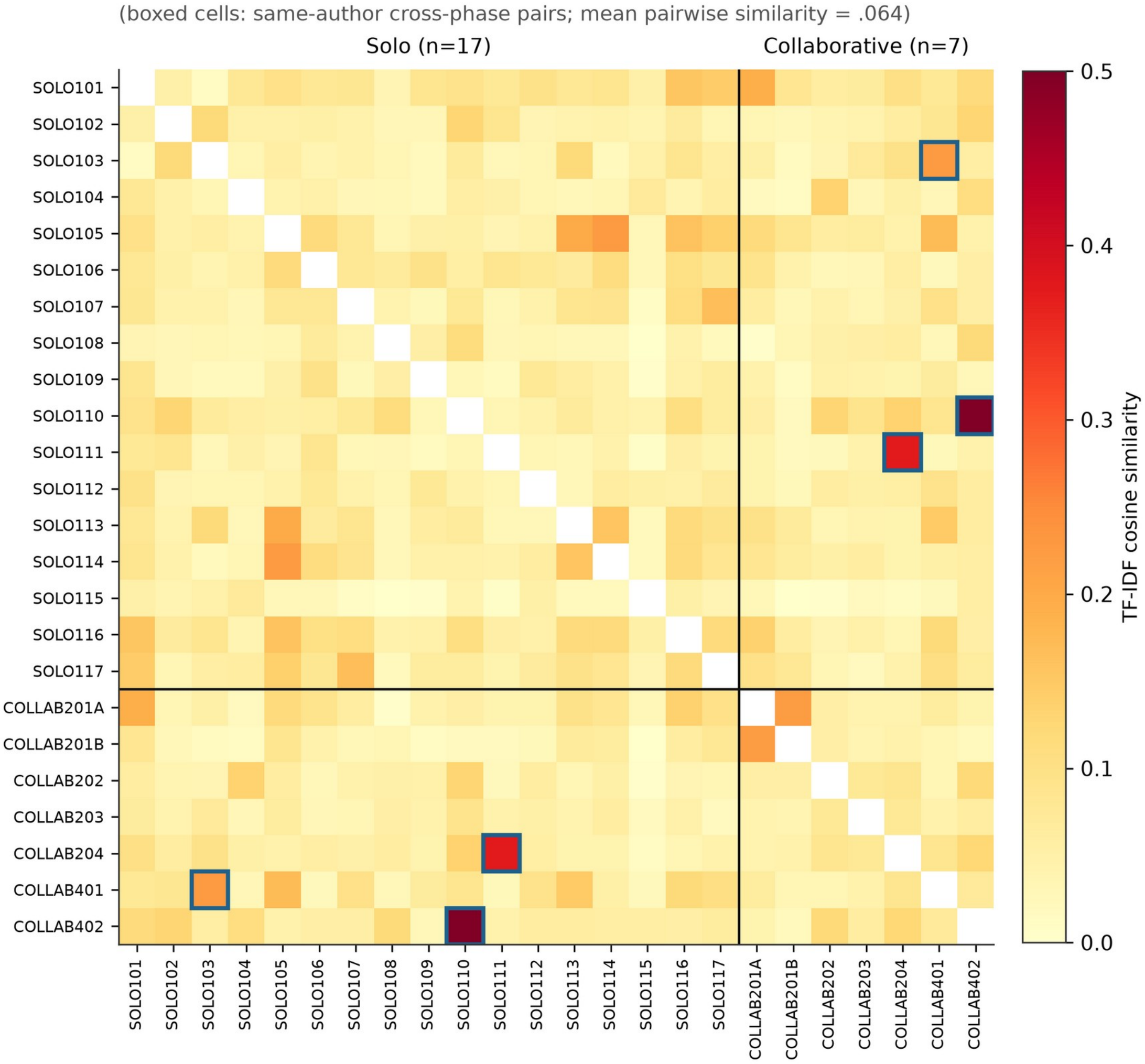

## 4.4 Cognitive Inertia and Attrition

During the workshop, the Rupture intervention forced users to step away from seamless solo generation and negotiate new constraints in groups. Introducing this friction was costly: 39% of the participants (9/23) dropped out between T1 and T3 (see Figure 6). Dropped participants had reported higher baseline trust and reliance in AI (2.74 vs. 2.29; Welch $t = 1.79$, $p = .092$, $d = 0.78$)—a medium-to-large effect that falls short of conventional significance at this sample size. The continuous analysis is less ambiguous: the number of study phases a participant completed (T1–T3) correlated negatively with baseline AI trust ($\rho = -.43$, $p = .043$, $n = 23$). Baseline ownership, by contrast, did not predict completion ($\rho = -.08$, n.s.), so attrition tracked reliance on AI rather than attachment to one’s own work. This pattern is consistent with the fatigue mechanism described by Tian & Zhang (2025): users habituated to frictionless cognitive offloading, when forced to actively re-engage with the design process, preferred to disengage entirely rather than negotiate with the Quasi-Creature.

This pathway has a demographic face. Participants aged 18–24 reported significantly higher baseline trust and reliance in AI than those 25 and older (2.91 vs. 2.12 on the 5-point scale, $p = .008$)—the clearest demographic division in the sample—and completed the study at far lower rates (33% vs. 83%; Fisher’s exact $p = .032$). No comparable differences emerged by degree level or program of study. The cohort most acculturated to generative AI was the one most likely to exit when friction was introduced.

**Figure 6 — Participant Attrition by Baseline AI Trust**
*Cognitive Inertia: Dropped participants exhibited higher baseline reliance on AI prior to the cognitive friction intervention.*

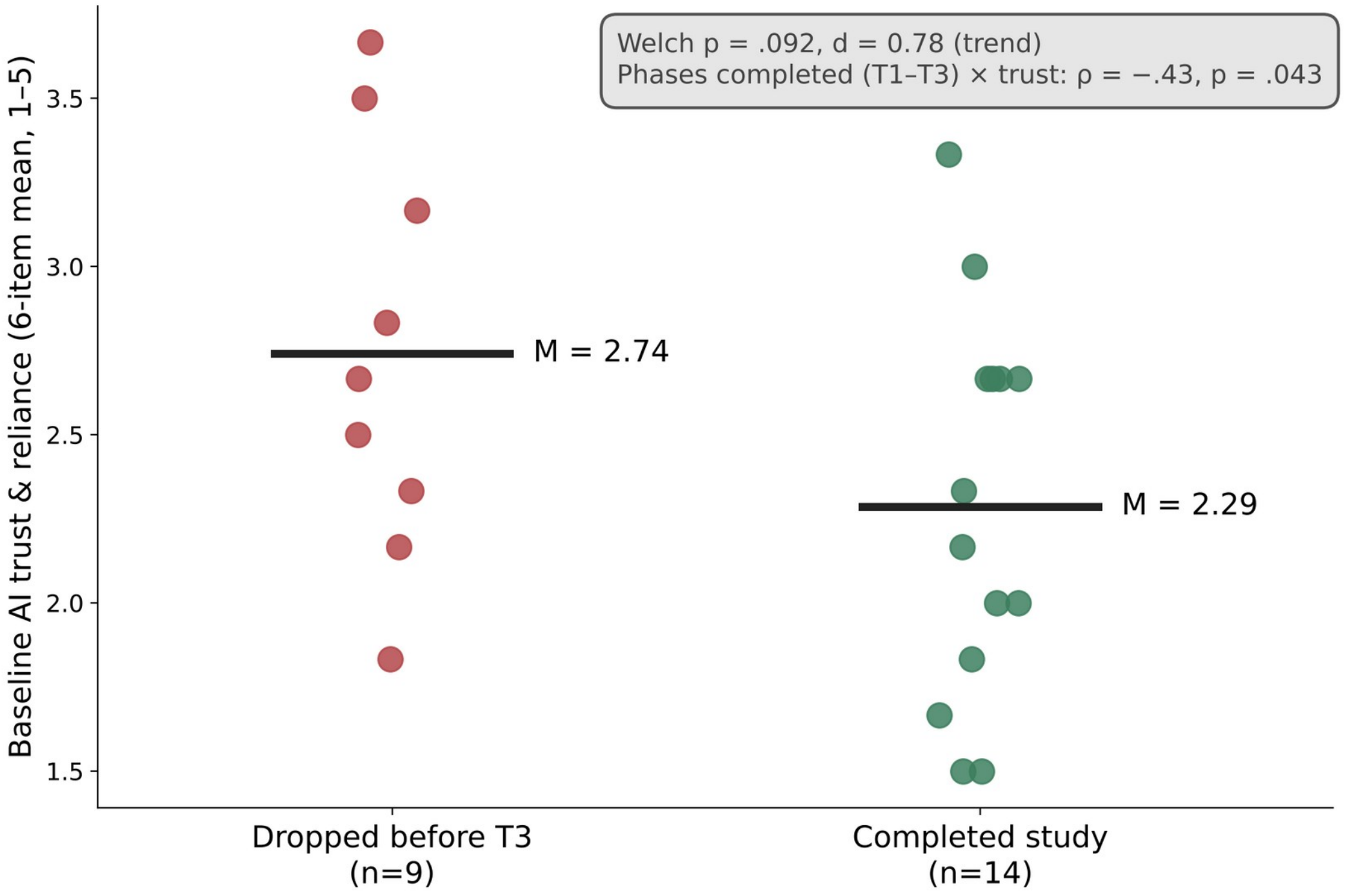

## 4.5 Counterfeit Assessment: The Juror’s Side of the Artifact

The expert panel was recruited to provide the anchor against which Counterfeit Agency is measured. A parallel analysis of the jurors’ own judgments reveals that deception operates on their side of the artifact as well—inverting from the creator’s evaluative miscalibration back toward Robinson et al.’s (2020) provenance deception.

Every concept text the jurors evaluated had been generated by the AI. Yet jurors judged the concepts to be human-written in 39.0% of their 118 ratings (46/118) and declared themselves unsure in a further 14.4% (17/118): a majority of expert evaluations (53.4%) failed to detect or withheld detection of the AI. These jurors were not unaware in Robinson et al.’s (2020) strict sense—the instrument itself told them that AI authorship was possible—but they could not discern it, which is the assessment-layer analogue of the counterfeit encounter. The counterfeit, introduced in production, propagated downstream into evaluation.

Perceived authorship carried a substantial rating premium (see Figure 7). Ratings in which the juror believed the concept human-written scored substantially higher on composite OUP (6.45 vs. 5.18; Welch $t = 3.71$, $p < .001$, $d = 0.74$), driven by large, statistically significant advantages in both User-Value (6.39 vs. 4.87; Welch $t = 2.80$, $p = .006$, $d = 0.56$) and Producibility (7.41 vs. 5.98; Welch $t = 3.10$, $p = .003$, $d = 0.61$); Originality also exhibited a positive trend (5.54 vs. 4.67; Welch $t = 1.75$, $p = .084$, $d = 0.35$). Critically, this authorship premium survives when controlling for intrinsic concept quality. Concept-centering each rating (subtracting that concept’s mean across jurors) removes concept-level quality differences entirely: jurors who believed a given concept was human-written awarded it significantly higher concept-centered OUP (+0.54 vs. −0.49; Welch $t = 3.33$, $p = .001$, $d = 0.66$), User-Value (+0.61 vs. −0.67; $p = .007$), and Producibility (+0.68 vs. −0.49; $p = .005$; Originality +0.33 vs. −0.33, $p = .13$, n.s.). Evaluators judged the exact same concept approximately one full point higher simply when they believed it was authored by a human. These results do not depend on the two pilot jurors whose instrument described the study’s premise (§3.4): excluding their 10 ratings (28 jurors, 108 ratings), the raw premium is 6.68 vs. 5.21 ($p < .001$), the concept-centered premium +0.65 vs. −0.56 ($p < .001$), the AGS +0.61 ($p = .018$), and the collaborative–solo AGS contrast +1.29 vs. +0.33 ($p = .037$).

This entanglement of authorship attribution and value attribution also illuminates the finding of §4.2: the positive relationship between AI-vocabulary overlap and juror Originality was concentrated in concepts that a strict majority of jurors judged human-written ($\rho = .74$, $p = .037$, $n = 8$; ties excluded), while showing no reliable correlation in concepts recognized as AI-written ($\rho = .26$, $p = .42$, $n = 12$; see Appendix §I for sensitivity across tie-breaking rules, where the Human-judged correlation remains stable at $\rho = .73$–$.79$ while the AI-judged group ranges from $\rho = .06$ to $.40$). AI-derived fluency converted into perceived originality most efficiently when its provenance went undetected.

Qualitative rationales recorded by the jurors explain how this conversion occurred in practice. Evaluators repeatedly mistook the custom chatbot’s course-specific retrieval-augmented generation (RAG) terminology and rhetorical polish for the bespoke signature of a human practitioner. For example, evaluating `COLLAB402` (which had one of the highest AI-vocabulary overlaps in the corpus at .459), a juror who rated the concept `Human` (composite OUP = 6.67) pointed directly to its technical vocabulary—*“phenomenological,”* *“co-evolution cycles,”* and *“reaction-capture cards”*—as proof of human authorship: *“These terms seem specifically tailored to the concept, rather than an average created by an LLM… I feel the specific tone, voice, and writing style of a human.”* Similarly, on `SOLO110` (the second-highest AI-vocabulary overlap in the corpus at .486), a juror who judged it `Human` (User-Value = 10, Producibility = 8) credited *“some overly poetic areas that actually made sense”* to human creative intuition. Conversely, when jurors attempted to spot AI, their structural heuristics pointed in opposite directions: some evaluators cited *“a lot of detail and strong structure”* as diagnostic of AI generation (`SOLO104`, `SOLO117`), whereas others praised *“well-structured”* organization and clear concept-to-step progression as diagnostic of human craft (`SOLO106`, `SOLO108`). The comments also show that these judgments were relative rather than absolute: jurors compared each concept with the others in their set (*“Having reviewed the other two concepts, I suspect this one could be AI-generated because it has a lot of detail and strong structure”*; *“I just evaluated the same concept, but without all the details and structure. Therefore, I assume that this was generated by AI”*). Authorship was inferred from contrast with whatever else a juror happened to see, not from any stable marker of machine text.

Finally, juror AI familiarity did not confer detection: more AI-familiar jurors were significantly *more* likely to judge a concept human-written (rating-level: $\rho = .27$, $p = .003$; juror-level aggregated across 30 jurors: $\rho = .44$, $p = .016$), and no less likely to judge it AI-written ($\rho = -.13$, $p = .159$). Moreover, higher familiarity also predicted fewer “Not Sure” responses ($\rho = -.19$, $p = .038$): familiarity conferred subjective confidence rather than objective discernment. Familiarity appears to normalize AI-typical fluency rather than sharpen sensitivity to it—a caution for any account of “AI literacy” that equates exposure with discernment. Nor were these effects driven by any juror subgroup: neither industry background (including the five automotive-sector jurors evaluating these EV concepts; centered OUP Welch $p = .94$, Turing $\chi^2$ $p = .99$), nor seniority (Kruskal-Wallis $p = .31$), nor doctoral education (PhD centered OUP Welch $p = .69$, Turing $\chi^2$ $p = .11$) produced measurable differences in concept-adjusted scoring or detection accuracy (all $p \geq .10$). Domain proximity, like AI familiarity, conferred no discernment.

Two causal readings of the authorship premium are possible, and both serve the argument. Jurors may have rewarded concepts *because* they read as human; or jurors may have inferred humanity *because* they judged the concepts good. In either direction, quality attribution and authorship attribution are entangled—which means expert assessment is not the independent, context-free check that calibration measures such as the AGS implicitly assume. This is why §4.1 reports a provenance-adjusted AGS and rests the Counterfeit Agency claim chiefly on the Originality gap, which survives that adjustment; we return to the limitation in §7.

**Figure 7 — Juror Evaluations by Perceived Authorship**
*Counterfeit Assessment: concepts believed human-written received significantly higher User-Value, Producibility, and composite OUP scores ($p < .01$). All 24 concept texts were AI-generated.*

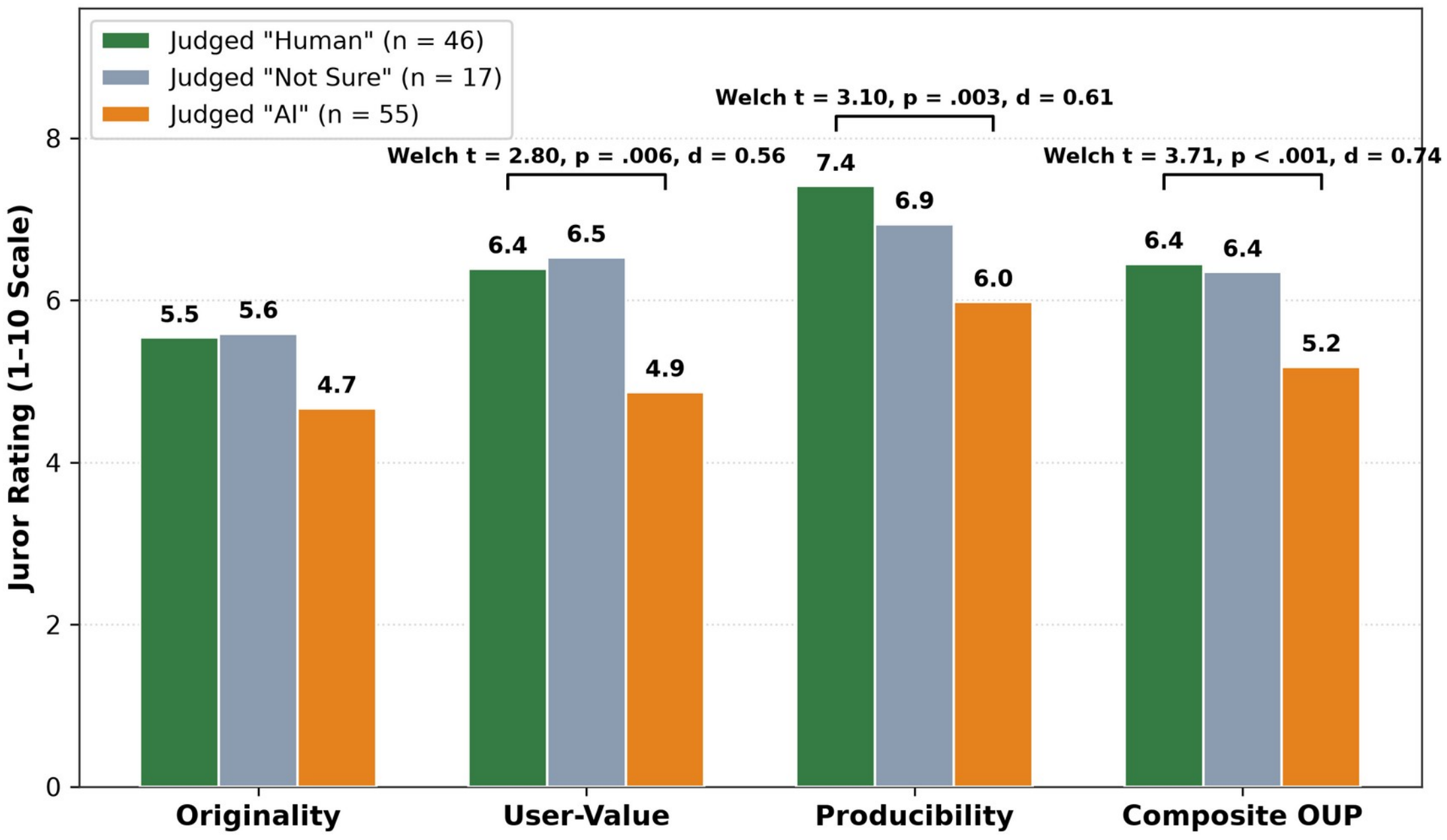

# 5. Discussion: Above the Valley—When the Illusion Holds

The findings from the Move 78 experiment provide a tangible illustration of what occurs when human cognition merges with the alien architecture of the Quasi-Creature. The interaction shifts human behavior from context-sensitive, interpretive reasoning to pattern-aligned generation. Notably, none of the costs we document requires a visible breach: they are the costs of the dashed path in Figure 1—the illusion that holds—rather than of the Uncanny Valley of Agency itself.

Building on Robinson et al. (2020), we see that deception in human-AI interaction is not limited to mistaken identity—and not limited to one side of the artifact. Counterfeit Agency illustrates that even when the AI’s non-human identity is fully known to the creator, its humanlike fluency and asymmetric reinforcement mislead the user about the originality—and, less robustly, the quality—of the joint work while quietly eroding intimate ownership of the text. Counterfeit Assessment illustrates that the same fluency then misleads downstream evaluators about the artifact’s provenance, and that their valuations shift by a full point on a 10-point scale with that attribution. The two are entangled: because evaluators penalize what they recognize as AI and reward what they do not, the very yardstick of creator calibration moves with provenance beliefs. The AI acts as an amplifier of output, but an eroder of expertise (Ehsan et al., 2026)—and the erosion is invisible precisely because the downstream assessment environment rewards what it fails to detect.

## 5.1 Context Blindness as a Distributed Condition

The study documents context failure at every layer of the service chain. Participants did not carry the stated explicit framing into their exchanges with the AI and did not decode the playful tacit framing of the brief; the single attempt to interrogate the explicit framing was rerouted by the AI into its service-design training distribution (*evidencing*); and the jurors, by design, evaluated without the workshop framing. Even the two pilot jurors who were given a description of the study’s premise could not put it to use. One wrote that it *“feels challenging to measure or scale without knowing what ‘The human participants, however, possessed the exclusive, context-aware information from the physical room’ mean to participants … In fact, I don’t have understanding what ‘Physical Condition’ this research referring to”*; another found that *“the connection between Dance skills and EV Charging didn’t make sense without additional explanation.”* Told that a context existed, these evaluators could neither interpret it nor find it in the concept texts. Context Blindness, on this evidence, is not an individual pathology induced in the user. It is a distributed property of AI-mediated creative systems, radiating from the Quasi-Creature’s own contextlessness: the entity with no room to read sits at the center of a chain in which, layer by layer, nobody reads the room.

While the tacit “EV Dance” (*evidence*) pun served as an intentionally high-threshold boundary probe—testing whether playful phonetic ambiguity could survive a workflow that decomposed the prompt into literal tokens—the near-absence of the explicit framing from the human-AI exchange and the predominance of AI-supplied vocabulary in the concepts (59% vs. 33% traceable to participants’ own prompts) suggest that cognitive offloading does not merely reduce effort; it imports the machine’s specific blindnesses into human and group cognition.

## 5.2 The Misaligned Selection Environment

In evolutionary terms (Campbell, 1960), the fitness landscape of creative work is defined not by the brief but by its selectors. Here the two forces of the creative ecology pointed in the same direction: the AI narrowed variation toward its training distribution, and the assessment environment selectively retained exactly that distribution—mistaking domain-tuned RAG vocabulary for bespoke human voice, rewarding fluency it could not identify as machinic, and structurally unable to price the contextual fit it had never been told about. Convergence, in this light, is not the evolutionary process failing; it is the process working correctly inside a misaligned selection environment. And, by analogy with service-dominant logic (Vargo & Lusch, 2004; Vargo, Maglio, & Akaka, 2008), the juror data echo the idea of value-in-context: the identical artifact carried different value depending on the evaluator’s beliefs about its authorship. Quality was constituted in the assessment encounter, not resident in the artifact.

## 5.3 Implications for Creative Professionals: Reading the Room

For creative professionals whose AI-assisted artifacts are assessed by clients, managers, and other project stakeholders, these results invert the intuitive prescription. If assessment environments reward AI-typical fluency and perceived human authorship, then the individually rational strategy is maximal AI adoption with concealed provenance. The Average Trap ceases to be a cognitive failure to be trained away and becomes a market equilibrium: each professional’s convergence is privately rewarded while the field’s semantic diversity—a commons—erodes. Meanwhile the professional pays the hidden private tax our T1→T2 data illustrate: AI-assisted work that feels markedly less one’s own than personal work ordinarily does, a shortfall largest among those who trust the machine most, followed in collaborative settings by a False Rebound that inflates collective overconfidence without improving expert-judged quality.

What remains scarce in such an ecology is not fluency, which the AI supplies to everyone at near-zero marginal cost, but *context work*: reading what an assessment situation actually rewards, as distinct from what it declares; carrying tacit meaning across layers the AI cannot cross; and making legible to evaluators what they were never told. “Reading the room” admits a cynical deployment—concealment—and a professional one: surfacing the operative reward structure before production begins, disclosing provenance, and renegotiating assessment criteria so that contextual fit and semantic distinctiveness, the contributions that remain distinctly human, are what get priced.

Escaping the comfortable illusion above the valley therefore requires confronting the double-edged sword of literacy (Tian & Zhang, 2025) on both sides of the artifact. Producers need verification literacy to audit AI outputs and resist the Average Trap—at a real cost in cognitive effort and, as our attrition data show, in participation itself—a cost that fell heaviest on the youngest, most AI-acculturated cohort. To counteract this drift toward cognitive surrender, design frameworks must draw upon the learning sciences construct of **“productive struggle”** (Hiebert & Grouws, 2007; Kapur, 2016). In educational theory, productive struggle posits that effortful, challenging cognitive engagement is indispensable for developing deep conceptual models and creative self-efficacy; delivering frictionless answers truncates this developmental cycle. In human-AI collaboration, “productive friction” operates as the technological scaffold that compels productive struggle—forcing meta-cognitive monitoring and defending authentic human agency against synthetic fluency. Evaluators, meanwhile, need something our juror data show mere familiarity does not provide: calibrated discernment, since greater AI familiarity went with *more* “human” attributions and fewer “not sure” responses, not with better detection.

# 6. Conclusion

As generative AI becomes deeply embedded in creative and academic workflows, we can no longer design systems that optimize solely for seamless generation and frictionless output. A seamless interface with a Quasi-Creature simply accelerates cognitive offloading, Counterfeit Agency, and Context Blindness—and the resulting homogenization propagates undetected because the assessment layer rewards the very fluency it cannot recognize as machinic.

To preserve human agency and cognitive diversity, future AI-mediated design environments must intentionally integrate “productive friction” to support human “productive struggle” and build “sociotechnical immunity” (Ehsan et al., 2026)—extending both beyond the production interface to the assessment layer. On the production side, systems should act as cognitive scaffolding that forces meta-cognitive reflection, anchors users to their physical and evidentiary contexts, and challenges the descent into the Average Trap and collaborative False Rebounds. On the assessment side, selection environments must be made honest: provenance disclosure norms, calibration training for evaluators, and evaluation rubrics that operationalize originality against corpus baselines rather than felt impressiveness. A room that cannot be read honestly will be gamed. The Uncanny Valley of Agency is at least a visible failure; the greater risk is the smooth surface above it, where nothing breaks and nothing is noticed. Only by designing interactions—and assessments—that require active, negotiated meaning-making can we make that surface legible.

# 7. Limitations and an Invitation to Replicate

This paper reports an **illustrative experiment**: a single-site, single-session probe designed to surface, operationalize, and connect Counterfeit Agency, Generative Convergence, Context Blindness, and Counterfeit Assessment—not to estimate population effects. Its findings should be read in that spirit, and several limitations bound them accordingly.

First, the sample is small and attrition substantial: 23 participants began the protocol, 14 completed it, and several subgroup contrasts (notably the collaborative-concept analyses, $n = 7$) are exploratory and underpowered; the participant funnel—from 35 identifiable individuals to 23 protocol entrants and 14 completers—should be read as a feature of a demanding multi-phase protocol rather than concealed.

Second, the study is a single-session, multi-phase workshop; the long-term dynamics of expertise erosion described in §2.4 are inferred, not observed over time. The phases also ran in a fixed order with no solo condition at T3, so the solo–collaborative contrasts confound collaboration with time, practice, and the Rupture; and the ownership referent changed from a past personal project (T1) to the workshop concepts (T2, T3), so the T1→T2 contrast compares AI-assisted work with a personal reference point rather than tracking one artifact.

Third, juror ratings are nested within 30 jurors and analyzed here without multilevel modeling; the juror-familiarity result in particular should be treated as preliminary. The same power constraint applies to all subgroup contrasts among jurors (30, split at most 5/25 for automotive or 4/26 for doctoral education) and participants (21 with matched demographics): reported subgroup nulls indicate no detectable distinction, not demonstrated equivalence; given the number of exploratory comparisons performed, isolated results near $p = .05$ should be discounted; and participant-level collaborative analyses inherit non-independence, since teammates share juror evaluations.

Fourth, the jurors evaluated without access to the workshop’s framing (two pilot jurors saw a brief description of the study’s premise; all results hold without them). This asymmetry has ecological validity—stakeholders rarely share the designer’s full context—but it means the AGS conflates genuine miscalibration with information asymmetry: a participant who had decoded the evidentiary context could have earned no juror credit for it. The AGS is also sensitive to jurors’ beliefs about authorship: under a provenance adjustment the composite gap is no longer significant, and only the Originality gap remains robust (§4.1).

Fifth, the causal direction of the juror authorship premium cannot be established from these data; perceived humanity may drive valuation or valuation may drive attributed humanity. Because every evaluated text was AI-generated and the instrument itself raised the possibility of AI authorship, the study also cannot estimate jurors’ base rate of “human” judgments for genuinely human-written concepts, nor how judgments would change without that prompt; and jurors’ comments show that authorship was often inferred by contrast with the other concepts in their set.

Sixth, the contextual-resonance item was removed from the juror instrument after pilot feedback that the form was too long—a decision we report both for transparency and as an instructive reflexive datum: contextual assessment was the first casualty of friction reduction within the research apparatus itself, enacting in miniature the seamlessness-over-context dynamic this paper theorizes.

Seventh, the inter-concept semantic analyses are lexical (TF-IDF cosine); embedding-based semantic similarity could differ, and the demographic permutation tests—run on 15 solo concepts with only four authors in the youngest age cell—can detect only large group signatures. Because the concept texts are AI output, their high overlap with the chat corpus is close to definitional; the vocabulary-source analysis addresses this but is itself limited—AI responses are much longer than participants’ prompts (median 416 vs. 89 distinct stems), words participants typed may have echoed earlier AI turns, and chat logs could be linked to survey records for only 16 of 17 solo participants.

Finally, and constructively: the protocol, instruments (including the two-layer context probe), measures, analysis plan, and the data behind every figure are documented in §3 and the Supplementary Statistical Appendix precisely so that this study can travel. We present Move 78 as a replicable template rather than a finished estimate, and we explicitly invite direct and conceptual replications—with larger and more diverse samples, multiple sites and cultural contexts, preregistration, counterbalanced or parallel solo and collaborative conditions, a constant ownership referent across waves, embedding-based semantic measures, human-authored baseline concepts for the juror Turing task (and a juror arm not asked about authorship), and multilevel modeling of juror panels—to test whether Counterfeit Agency,

Generative Convergence, and Counterfeit Assessment behave as systematically beyond this first probe as they did within it.

# Acknowledgments

We thank the workshop participants and the thirty design professionals who served as jurors.

# Declarations

**Ethics and consent.** The study did not undergo formal institutional review board review. All workshop participants provided informed consent at registration (T0), before any study data were collected, and expert jurors took part voluntarily and gave informed consent. Participant and juror identities are not reported; concepts are referred to only by anonymized codes, and quotations are attributed by role.

**Data availability.** De-identified survey, juror, and interaction-log data are available from the authors on reasonable request. Every statistic reported in the paper is documented in the Supplementary Statistical Appendix below.

**Use of generative AI.** Generative AI tools (Anthropic’s Claude) assisted the authors with data-analysis code, figure preparation, and language editing. The authors reviewed all AI-assisted output and take full responsibility for the content of this paper. The custom chatbot used by workshop participants is part of the study itself and is described in §3.3.

# Appendix: Supplementary Statistical Appendix

This appendix documents every statistic reported in the paper, the construction of each variable from the raw instruments, and the data underlying each figure. Section letters (A–K) are those cited in the main text.

## A. Data files

| File | Content | Rows / units |
|---|---|---|
| Survey_T0 (Responses) | Registration, consent, demographics (degree, program, age range) | 26 rows = 23 unique participants + 1 facilitator entry + 1 “test test” row + 1 duplicate submission |
| Survey_T1 (Responses) | Baseline: DANCE associations, creative self-efficacy (CSE-3), creative autonomy (BPNS-A, 4 items), AI trust/reliance (CPRS-6 adapted, 6 items, 1–5), psychological ownership of *a past personal project* (PO-7, 1–7), AI-usage control items | 23 participants |
| Survey_T2 (Responses) | ELECTRIC associations, solo concept documentation, self-OUP (10-pt), autonomy, trust, ownership of the solo concept | 17 participants |
| Survey_T3 (Responses) | VEHICLE associations, group size/teammates, collaborative concept documentation, self-OUP, autonomy, ownership of the collaborative concept | 14 participants |
| Juror Panel v5 - Responses | 118 ratings: OUP (10-pt), Turing judgment (Human/AI/Not Sure), juror industry/specialty/education/experience/AI familiarity, qualitative comments (50 non-empty), pilot ContextualResonance (10 ratings, 2 jurors) | 30 jurors × 3–5 ratings (23 concepts × 5 ratings, 1 concept × 3 ratings) |
| Juror_Panel_v5 - Concepts | 24 concept texts (the AI-generated concept field, citation markers removed; all 24 received juror ratings) | 24 concepts |
| MCM-messages (May 8–12) | Full human-AI chat log | 480 messages; 240 human. Workshop day (May 8): 235 human messages from 22 accounts (21 linked to survey participants by email or name; 1 unlinked). May 12: 5 facilitator test messages (excluded) |
| ServiceConceptsID-2 - ValidConcepts | Participant-to-ConceptID mapping (T2 solo, T3 collaborative) | 50 rows (17 T2 + 14 T3 sources, incl. teammate duplicates) |
| Registration_Move_78 (2026-Spring) | Pre-registration master list (student ID, name, email, check-in) | 29 unique registrants |

## B. Variable construction

- **Participant key**: institutional student email (fallback: form email), lowercased/trimmed; used to join all files. Chat-log accounts (mostly personal emails) are linked via the form-email field of T0–T3, or by full name where no email match exists (4 accounts).
- **Psychological ownership (PO)**: mean of 6 items (1–7; adapted from Van Dyne & Pierce, 2004): “This concept feels like it is mine” … “This is my idea.” Item 7 (“I consider this concept to be our collective output”) is excluded from the individual-ownership composite. **Referent by wave**: T1 instructions ask participants to think about “a past personal project that you developed or co-developed with someone”; T2 instructions refer to “the service concept that you developed alone”; T3 to the collaborative concept. T1 PO is therefore a pre-workshop reference level, not ownership of the T2 concept.
- **AI trust/reliance (TRUST)**: mean of 6 items (1–5, columns `18:24` in T1), adapted from the Complacency-Potential Rating Scale (Singh, Molloy, & Parasuraman, 1993): “I generally trust the output of AI tools…” … “Using AI tools allows me to reduce the effort I apply to verifying information.”
- **Creative self-efficacy**: mean of 3 items (T1; Tierney & Farmer, 2002). **Creative autonomy**: 4 items (BPNS autonomy subscale; Deci et al., 2001).
- **Self-OUP**: mean of self-rated Originality, User-Value, Producibility (10-pt) at T2 (solo) and T3 (collaborative).
- **Juror OUP**: per rating, mean of juror O, U, P (10-pt); per concept, mean across that concept’s jurors.
- **AGS (concept-level)**: mean self-OUP of the concept’s creator(s) minus the concept’s mean juror OUP. For multi-author collaborative concepts, self-OUP is the arithmetic mean across the concept’s co-authors (`COLLAB401` aggregates 4 authors, `COLLAB402` aggregates 2, while `COLLAB201A` and `COLLAB201B` were submitted by the two members of the same dyad with 1 author each; each of the remaining collaborative concepts has 2 authors). **AGS (participant-level)**: the participant’s own self-OUP minus their mapped concept’s mean juror OUP (via ValidConcepts mapping). Positive AGS = evaluative overconfidence.
- **Concept-centered juror scores**: rating minus the mean of all ratings of the same concept (controls for non-random juror-concept assignment).
- **Provenance-adjusted juror scores (exploratory)**: each rating is shifted by (mean concept-centered score of the reference judgment − mean concept-centered score of its own judgment). Mean concept-centered OUP by judgment: Human +0.54, Not Sure +0.13, AI −0.49. Assumes an additive authorship premium; computed separately for O, U, P and OUP.
- **Completion**: presence of the participant key in T3. **Phases completed**: number of protocol waves completed among T1, T2, T3 (range 1–3). The registration survey (T0) is not counted as a phase.
- **Lexical overlaps**: TF-IDF cosine similarity, concept text vs. (a) AI chat responses, (b) each association set. Because concept texts are the AI-generated field, overlap (a) largely measures how much chat text was carried over.

- **Vocabulary source**: for each T2 participant whose chat account could be linked ($n$ = 16 of 17), each distinct content word of the solo concept text (lower-cased, alphabetic tokens of ≥3 characters, scikit-learn English stop-words removed, Porter-stemmed; chatbot citation markers removed) is classed as (i) present in the participant’s own workshop-day prompts, (ii) present only in the AI’s responses to that participant, or (iii) in neither. Association uptake = share of a participant’s T1–T3 association stems that appear in their prompts, concept, or the AI responses.
- Software for all analyses below: Python 3.12, pandas, SciPy (`scipy.stats`), scikit-learn, NLTK (Porter stemmer). All tests two-tailed, $\alpha = .05$. Spearman for ordinal associations; paired $t$ + Wilcoxon for within-participant change; Welch $t$ + Mann-Whitney for group contrasts; Fisher’s exact for completion; chi-square for Turing distributions.

## C. Sample funnel and demographics

- Funnel: 29 pre-registered (registration list: 29 unique emails and student IDs; check-in column blank) + 6 on-site participants appearing in T0/T1 but not in registration (assigned codes W1–W6 in the identity reconciliation; one walk-in shares a surname with a pre-registered participant and was author-confirmed as a distinct individual) = **35 identifiable individuals**. Excluded from the count: one facilitator consent entry and one “test test” row. Three registrants were matched to survey responses by normalized full name where emails contained typos (misspelled institutional domain, missing numeric suffix) or names were shortened on forms. Funnel: 35 → 23 began protocol (T1) → 17 completed T2 → 14 completed T3. Attrition 39% = 9/23 (T1→T3).
- Participant demographics (T0; 23 unique participants after removing the facilitator entry, the “test test” row and one duplicate submission): degree M.B.I. 11, M.A. 4, M.F.A. 4, B.F.A. 4 (19/23 = 83% graduate); age 25–34: 13, 18–24: 10 (all 18–34); program: service design 10 (43%), design management 9 (39%), other 4 (creative business leadership, production design, industrial design, user experience design). Of these, 21 also completed T1 (matched T0+T1 $n$ = 21).
- Jurors (30; completed panel, Sep 2026): industry — technology & software 8, design & innovation consulting 7, automotive 5, education & academia 3, government/public/NGO 2, other 2, financial services 1, energy & utilities 1, consumer goods & retail 1; experience — 20+ yrs 9, 11–20 yrs 9, 6–10 yrs 8, 3–5 yrs 3, 0–2 yrs 1; education — Master’s 19, Bachelor’s 6, Doctorate/Ph.D. 4, Other 1 (total = 30); ratings per juror 3–5 (mean 3.93); ratings per concept 3–5 (23 concepts × 5, `SOLO104` × 3).

## D. Psychological ownership (Figure 2)

6-item composite means: T1 (past personal project) = 5.42 ($n$ = 23); T2 (solo AI-assisted concept) = 4.13 ($n$ = 17); T3 (collaborative concept) = 4.67 ($n$ = 14).

| Change | Paired means | n | t (df) | p | Wilcoxon p | dz |
|---|---|---|---|---|---|---|
| T1→T2 (Trap) | 5.35 → 4.13 | 17 | 2.56 (16) | .021 | .076 | 0.62 |
| T2→T3 (False Rebound) | 3.75 → 4.67 | 14 | −1.78 (13) | .098 | .132 | 0.48 |
| T1→T3 | 5.33 → 4.67 | 14 | 1.54 (13) | .148 | .148 | 0.41 |

Because the T1 referent differs from the T2/T3 referent (§B), T1→T2 and T1→T3 compare ownership of AI-assisted workshop concepts with ownership of a past personal project.

Baseline trust × PO difference (T1−T2): Spearman $\rho = .534$, $p = .027$, $n = 17$. Baseline trust × T1 PO: $\rho = .10$, n.s. Creative self-efficacy × T1 PO: $\rho = .35$.

## E. Agency Gap Score (Figure 3)

Concept-level (all 24 concepts with juror ratings: 17 solo, 7 collaborative):

- AGS (Self − Panel): $M = +0.72$, $SD = 1.12$; positive in 18/24 concepts (75.0%); one-sample $t(23) = 3.16$, $p = .0044$; Wilcoxon $p = .0056$; $d = 0.64$.
- Originality gap (Self-O − Juror-O): $M = +1.62$, $SD = 1.82$, $t(23) = 4.37$, $p = .0002$.
- User-Value gap (Self-U − Juror-U): $M = +1.18$, $SD = 1.94$, $t(23) = 2.98$, $p = .0067$.
- Producibility gap (Self-P − Juror-P): $M = -0.64$, $SD = 2.17$, $t(23) = -1.44$, $p = .164$ (n.s.).
- By condition: collaborative +1.48 ($SD = 0.82$, $n = 7$) vs. solo +0.41 ($SD = 1.09$, $n = 17$); Welch $t = 2.63$, $df = 15.0$, $p = .0190$, MW $U = 93.5$, $p = .0333$, Cohen’s $d = 1.10$ (unweighted average-variance formula $d = (M_1 - M_2)/\sqrt{(s_1^2 + s_2^2)/2}$; pooled $n$-weighted formula gives $d = 1.04$). Phase order was fixed (solo always before collaborative), so this contrast confounds condition with order.
- Condition mechanism (panel score equality): juror evaluations did not differ by condition: collaborative vs. solo juror OUP 5.83 vs. 5.85 (Welch $t = -0.05$, $p = .96$), whereas collaborative creators evaluated their work significantly higher than solo creators (7.31 vs. 6.25; Welch $t = 3.39$, $p = .0027$). The condition effect is driven by self-rating inflation (“False Rebound”).
- Within-participant paired test (14 participants observed across both solo and collaborative phases): individual AGS rose from +0.34 in the solo phase to +1.43 in the collaborative phase, mean change +1.09 ($SD = 1.08$), paired $t(13) = 3.77$, $p = .0023$, Wilcoxon $p = .0035$, $d_z = 1.01$ (exploratory; teammates share juror scores).
- Sensitivity check (excluding `SOLO104` with 3 ratings): AGS $M = +0.74$, $SD = 1.14$, one-sample $t(22) = 3.13$, $p = .0049$; condition contrast Welch $p = .023$, Mann-Whitney $p = .045$ (robust).
- Sensitivity check (excluding the 2 pilot jurors / 10 ratings; 28 jurors, 108 ratings): AGS $M = +0.61$, $p = .018$; condition contrast collaborative +1.29 vs. solo +0.33, Welch $p = .037$.
- **Provenance-adjusted AGS (exploratory; §B)**:
  - All ratings adjusted to a “Human” belief: composite AGS $M = +0.18$, $p = .44$ (n.s.; positive in 15/24); Originality gap +1.29, $p = .0019$; User-Value gap +0.57, $p = .157$.
  - All ratings adjusted to an “AI” belief: composite AGS $M = +1.22$.
  - Interpretation: the composite AGS is of the same magnitude as the panel’s authorship premium; the Originality gap is the component robust to jurors’ provenance beliefs.
- Self-juror agreement: solo U $\rho = .44$ ($p = .074$); solo O $\rho = -.26$ (n.s.); solo P $\rho = .27$ (n.s.); solo OUP $\rho = .29$ (n.s.); collaborative U $\rho = -.62$ ($n = 7$, $p = .139$, exploratory); collaborative O $\rho = -.32$ (n.s.); collaborative P $\rho = .47$ (n.s.); collaborative OUP $\rho = .143$ (n.s.).

Participant-level (via mapping): solo AGS $n = 17$; collaborative AGS $n = 14$ (all T3 respondents’ concepts evaluated).

- Baseline trust × collaborative AGS: $\rho = .327$, $p = .254$, $n = 14$ (exploratory; teammates share juror scores).
- Baseline trust × solo AGS: $\rho = .419$, $p = .094$, $n = 17$. Baseline trust × solo Originality gap: $\rho = -.006$, n.s.
- AGS by degree (M.B.I. +0.73 vs. others +0.10, $p = .54$) and age (18–24 −0.01 vs. 25+ +0.52, $p = .16$): n.s.

## F. Lexical analysis, vocabulary sources and context probe (Figure 4)

- TF-IDF cosine similarity of final concepts vs.: AI chat responses .831; ELECTRIC associations .042; DANCE associations .037; VEHICLE associations .024 (mean human association overlap ≈ .03). Concept-level AI overlap range .116–.503 (per-concept table available from the authors). Because the concept texts are the AI-generated field, the .831 value chiefly indicates that chat text was carried into the concepts largely unedited (Figure 4a).
- **Vocabulary source (Figure 4b; $n = 16$ solo participants with linked chat logs)**: share of each concept’s distinct content stems found in the participant’s own prompts $M = .33$ ($SD = .22$, median .34); only in the AI’s responses $M = .59$ ($SD = .25$, median .65); in neither $M = .08$ ($SD = .22$, median .00). AI-only > own-prompt share in 11/16; Wilcoxon $p = .034$. Concepts contained a median of 68.5 distinct content stems; participants’ prompts a median of 89 and the AI responses to them a median of 416 (length asymmetry noted in §K).
- **Association uptake** ($n = 16$; median 9 association stems per participant): share of a participant’s association stems appearing in their own prompts $M = .085$; in their concept $M = .115$ (9/16 concepts contain none); in the AI responses to them $M = .287$.
- Context probe: high-threshold tacit `EVIDENCE` pun decoded by 0/23 participants; the explicit evidentiary framing appeared in 1/235 workshop-day human chat messages (*“whats the meaning of evidence in your context”*, reinterpreted by the AI as servicescape *evidencing*). It appears in 0/31 concept submissions (17 T2 + 14 T3), but because the framing was the research team’s purpose rather than part of the design brief, that absence is not treated as evidence of Context Blindness.
- Pilot juror notes (2 jurors, 10 ratings with `ContextualResonance`): the pilot instrument described the study premise. Verbatim rationales include: *“It feels challenging to measure or scale without knowing what”The human participants, however, possessed the exclusive, context-aware information from the physical room” mean to participants. … In fact, I don’t have understanding what “Physical Condition” this research referring to.”*; *“The connection between Dance skills and EV Charging didn’t make sense without additional explanation.”*; *“It would’ve been helpful if an explanation was provided:”Cognitive Gap” seems about the environmental condition about this experiment.”* The second pilot juror’s rationales were single words (“Low.”, “Medium to High.”, “Unsure.”).

- AI overlap × juror Originality: $\rho = .515$, $p = .0100$ ($n = 24$). AI overlap × juror OUP: $\rho = .047$, n.s. AI overlap × AGS: $\rho = -.087$, n.s. Human-association overlap × juror Originality: n.s.

## G. Inter-concept semantic similarity (Figure 5)

Method: TF-IDF vectorization (English stopwords, sublinear tf) over the 24 concept texts; pairwise cosine similarity (276 pairs). Matrix ordered `SOLO101`–`SOLO117` then `COLLAB` concepts for Figure 5.

- Pairwise similarity: mean = .064, *SD* = .051, median = .052, range .000–.501.
- Condition blocks: within-solo .062 (136 pairs); within-collaborative .068 (21); cross-condition .066 (119) — no condition structure.
- **AI-routing of mutual similarity**: concept’s mean similarity to all other concepts × its AI-vocabulary overlap (i.e., how much chatbot language it carried over): $\rho = .809$, $p < .001$ ($n = 24$ with overlap data). Mutual similarity between concepts is carried by shared AI-derived vocabulary.
- Distinctiveness not rewarded (exploratory): mean similarity to peers × juror Originality $\rho = +.32$ ($p = .140$); × self Originality $\rho = +.40$ ($p = .057$); × AGS n.s.
- Idea capture: the two most similar pairs, and a third among the next most similar (≈ .22–.23), are same-author, cross-phase pairs, each sharing exactly one author per the mapping file — `COLLAB402~SOLO110` (.501), `COLLAB204~SOLO111` (.375), `COLLAB401~SOLO103` (.225).
- Human baseline (illustrative only; length-confounded): pairwise similarity among participants’ concatenated T1–T3 association sets ($n = 23$): mean .048, median .000 — most participant pairs shared zero association vocabulary.
- Demographic permutation tests (solo concepts with matched author demographics, $n = 15$; 10,000 label permutations; statistic = within-group minus between-group mean similarity): age (18–24 vs. 25+, 4/11): diff = −.001, $p = .97$; degree (M.B.I. vs. other, 8/7): diff = −.001, $p = .85$; program (service design vs. other, 7/8): diff = −.004, $p = .47$. Group contrasts on AI overlap and mean similarity all n.s.; the one directional trend (service-design authors’ AI overlap .284 vs. .378, $p = .094$) is discounted under multiple comparisons. Baseline trust × AI overlap: $\rho = +.35$, $p = .167$ ($n = 17$, n.s.).

## H. Attrition and demographics (Figure 6)

- Baseline trust, dropped ($n = 9$) vs. completed ($n = 14$): 2.74 vs. 2.29; Welch $t = 1.79$, $p = .092$; MW $p = .113$; $d = 0.78$ (pooled SD; trend).
- Phases completed (T1–T3) × baseline trust: $\rho = -.425$, $p = .043$, $n = 23$.
- Baseline (T1) PO × phases completed: $\rho = -.08$, n.s. — attrition is not predicted by ownership.
- Age 18–24 ($n = 9$) vs. 25+ ($n = 12$), matched T0+T1 $n = 21$: baseline trust 2.91 vs. 2.12, MW $p = .008$; completion 33% vs. 83%, Fisher $p = .032$; PO difference T1→T2 2.17 vs. 0.89 ($n = 4$ vs. 11; censored by attrition, n.s.).
- Nulls: program of study (service design vs. other: completion 62% vs. 62%, all measures n.s.); graduate vs. undergraduate ($n = 3$ undergrads, uninterpretable); M.B.I. self-OUP 6.58 vs. 5.62 ($p$

= .047) does NOT survive multiple-comparison correction (~28 tests run) and does not translate to AGS — excluded from the paper.

## I. Juror analyses (Figure 7)

All 24 evaluated concept texts were AI-generated. Every juror was asked to judge authorship (Human / AI / Not Sure), so all jurors knew AI authorship was possible.

- Turing judgments (118 ratings): AI 46.6% (55), Human 39.0% (46), Not Sure 14.4% (17) — detection failed or was withheld in 53.4% (63/118).
- Authorship premium (judged-Human vs. judged-AI ratings): OUP 6.45 vs. 5.18 (MW $U = 1760.5$, $p = .0007$, Welch $t = 3.71$, $df = 95.3$, $p = .0003$, $d = 0.74$); User-Value 6.39 vs. 4.87 (MW $p = .0075$, Welch $t = 2.80$, $p = .0063$, $d = 0.56$); Producibility 7.41 vs. 5.98 (MW $p = .0028$, Welch $t = 3.10$, $p = .0025$, $d = 0.61$); Originality 5.54 vs. 4.67 (MW $p = .0805$, Welch $t = 1.75$, $p = .0836$, $d = 0.35$, trend). All Cohen’s $d$ values for authorship premium use pooled SD.
- Within-concept centered scores (rating minus concept mean, controlling for concept quality): OUP +0.54 vs. −0.49 (Welch $t = 3.33$, $p = .0012$, $d = 0.66$); User-Value +0.61 vs. −0.67 ($t = 2.74$, $p = .0072$); Producibility +0.68 vs. −0.49 ($t = 2.85$, $p = .0053$); Originality +0.33 vs. −0.33 ($p = .13$, n.s.). Evaluators scored the exact same concept approximately 1.04 points higher in composite OUP when they believed it was human-authored (difference of the unrounded means; the rounded means above give 1.03).
- Sensitivity (excluding the 2 pilot jurors / 10 ratings; 28 jurors, 108 ratings): Turing AI 49.1%, Human 37.0%, Not Sure 13.9%; raw OUP premium 6.68 vs. 5.21 (Welch $p < .001$); concept-centered OUP +0.65 vs. −0.56 (Welch $p = .0003$).
- Not Sure ratings ($n = 17$): OUP 6.35 ($SD = 1.17$), User-Value 6.53 ($SD = 2.07$), Producibility 6.94 ($SD = 2.16$), Originality 5.59 ($SD = 1.80$); concept-centered OUP +0.13.
- AI overlap × juror Originality by concept Turing judgment: Under a strict majority rule excluding exact ties (8 Human, 12 AI, 4 ties excluded: `COLLAB203`, `COLLAB401`, `SOLO104`, `SOLO117`): Human-judged $\rho = .738$, $p = .037$ ($n = 8$); AI-judged $\rho = .257$, $p = .42$ ($n = 12$). Exploratory.
  - Sensitivity across tie-breaking rules:
    - Strict majority (ties excluded): Human $n = 8$, $\rho = .738$, $p = .037$; AI $n = 12$, $\rho = .257$, $p = .42$
    - Human = $H \geq A$, AI = $A > H$: Human $n = 12$, $\rho = .727$, $p = .007$; AI $n = 12$, $\rho = .257$, $p = .42$
    - Human = $H > A$, AI = $A \geq H$: Human $n = 8$, $\rho = .738$, $p = .037$; AI $n = 16$, $\rho = .396$, $p = .13$
    - Plurality incl. Not Sure (ties excluded): Human $n = 7$, $\rho = .786$, $p = .036$; AI $n = 9$, $\rho = .127$, $p = .74$
    - Order-dependent `idxmax` (interim rule): Human $n = 10$, $\rho = .733$, $p = .016$; AI $n = 12$, $\rho = .061$, $p = .85$. Across all rules, the Human-judged correlation remains strong and positive ($\rho \approx .73$–$.79$) while the AI-judged correlation is not statistically reliable ($\rho \approx .06$–$.40$).

- Qualitative juror rationales (50 non-empty comment fields across 118 ratings; jurors identified by role only):
  - Mistaking RAG terminology for bespoke human voice: `COLLAB402` (AI overlap = .459, rated `Human`, OUP = 6.67) praised *“phenomenological,”* *“co-evolution cycles,”* and *“reaction-capture cards”* as *“specifically tailored to the concept, rather than an average created by an LLM.”*
  - Mistaking synthetic poetic phrasing for human intuition: `SOLO110` (AI overlap = .486, rated `Human`, U = 10, P = 8) cited *“some overly poetic areas that actually made sense.”*
  - Opposite structural heuristics: structure/detail cited as evidence of AI (`SOLO104`, `SOLO117`) vs. cited as evidence of human authorship (`SOLO106`, `SOLO108`).
  - Relative, set-dependent judgments: *“Having reviewed the other two concepts, I suspect this one could be AI-generated because it has a lot of detail and strong structure”* (`SOLO104`); *“I just evaluated the same concept, but without all the details and structure. Therefore, I assume that this was generated by AI”* (`SOLO117`).
- Juror AI familiarity: rating-level correlation with judging “Human” $\rho = .271$, $p = .0030$ (118 ratings nested in 30 jurors; exploratory); judging “AI” $\rho = -.131$, $p = .1586$ (n.s.); judging “Not Sure” $\rho = -.191$, $p = .038$. Juror-level aggregation ($n = 30$ jurors): juror familiarity × proportion of ratings judged “Human” $\rho = +.436$, $p = .016$. Exposure conferred confidence and normalization of AI fluency rather than detection accuracy; it was not significantly associated with fewer “AI” judgments.
- Subgroup nulls (concept-centered scores; rating- and juror-level): automotive (5) vs. other (25) — centered OUP +0.02 vs. −0.00 (rating Welch $p = .941$, raw Producibility 7.05 vs. 6.60, Welch $p = .400$); Turing $\chi^2$ $p = .995$. Experience: Kruskal-Wallis $p = .314$; 20+ yrs (9 jurors) centered OUP −0.20 vs. +0.10 (rating Welch $p = .332$). Education: PhD (4 jurors) centered OUP +0.18 vs. −0.03 (rating Welch $p = .692$), Turing $\chi^2$ $p = .108$. All subgroup contrasts $p \geq .10$.

## J. Figure-to-data mapping

| Figure | Section | Internal Title & Data Source |
| --- | --- | --- |
| Visual Summary | Abstract | Graphical abstract — 3-panel synthesis (PO, AGS +0.72, lexical overlap .83 vs. .03, 30 jurors / 118 ratings, 53.4% non-detection, 6.45 vs. 5.18) |
| Figure 1 | §2.1 | `quasi_entity_cycle_v2.png` — Conceptual diagram (§2.1); theory figure |
| Figure 2 | §4.1 | `psychological_ownership_v2.png` — §D means (6-item PO across T1, T2, T3) |
| Figure 3 | §4.1 | `agency_gap_score_v2.png` — §E concept-level AGS by condition (Self − Panel: Solo +0.41, Collaborative +1.48) |
| Figure 4 | §4.2 | `lexical_similarity_v4.png` — (a) §F TF-IDF cosine values (.831 AI vs. .042, .037, .024 associations); (b) §F vocabulary-source shares (.33 own prompts, .59 AI-only, .08 neither; $n = 16$) |
| Figure 5 | §4.3 | `concept_similarity_heatmap_v2.png` — §G pairwise similarity matrix, ordered `SOLO101`–`SOLO117` then `COLLAB` |
| Figure 6 | §4.4 | `attrition_trust_v4.png` — §H baseline AI trust by dropped ($M = 2.74$) vs. completed ($M = 2.29$); annotation $d = 0.78$, phases (T1–T3) × trust $\rho = -.43$, $p = .043$ |
| Figure 7 | §4.5 | `juror_turing_premium_v2.png` — §I authorship premium (OUP/U/P/O by Turing judgment |

| Figure | Section | Internal Title & Data Source |
| --- | --- | --- |
| | | across 118 ratings) |

## K. Analytic caveats

Multiple exploratory comparisons across §§E, G, H, I (isolated $p \approx .05$ results discounted); juror ratings nested in 30 jurors without multilevel modeling; teammates share juror evaluations in participant-level collaborative analyses; subgroup contrasts underpowered (nulls = no detectable distinction, not equivalence); T2/T3 variables conditioned on survival to those waves; fixed phase order (solo always before collaborative) confounds condition with time and practice; the PO referent changes between T1 (past personal project) and T2/T3 (workshop concepts); participant identity reconciliation across files relies on normalized full names where emails contain typos, so the 35-individual count depends on those matches (all author-confirmed). Juror evaluations depend on perceived authorship, so the composite AGS is sensitive to provenance beliefs (§E); the provenance adjustment assumes an additive premium. All evaluated texts were AI-generated and the instrument raised the possibility of AI authorship, so jurors’ base rate of “Human” judgments for genuinely human-written texts is unknown. Two pilot jurors saw a description of the study premise (results robust to their exclusion). Inter-concept similarity is lexical (TF-IDF); embedding-based semantic measures may differ; the vocabulary-source analysis is length-asymmetric (AI responses ≈ 4.7× more distinct stems than prompts), cannot distinguish participant words that echo earlier AI turns, and covers 16 of 17 solo participants; chat-log linkage relies on name matching for 4 accounts; demographic permutation tests on 15 solo concepts (4 in the youngest cell) detect only large group signatures; collaborative concepts excluded from author-demographic similarity tests due to mixed authorship.